\pdfoutput=1
\PassOptionsToPackage{hyphens}{url}
\documentclass[a4paper,UKenglish,cleveref,autoref]{lipics-v2021}
\hideLIPIcs
\usepackage{algorithm}
\usepackage{algpseudocode}
\title{Subexponential Algorithms for \mbox{Vertex-Ordering Problems}}
\titlerunning{Subexponential Algorithms for Vertex-Ordering Problems}
\author{Junqi Tan}
{Institut f{\"u}r Informatik, Freie Universit{\"a}t Berlin, Germany}
{tanjunqi@zedat.fu-berlin.de}{}{}
\authorrunning{J. Tan}
\Copyright{Junqi Tan}


\begin{document}
\nolinenumbers
\hypersetup{pdfsubject={Preprint}}

\maketitle

\begin{abstract}
A vertex-ordering problem asks for an ordering of the
vertices of a graph that minimizes a given cost function.
The straightforward algorithm tries all $n!$ orderings
of an $n$-vertex graph. For many such problems, dynamic
programming over subsets of vertices reduces the running
time to $2^{O(n)}$.

In this paper, we give deterministic algorithms using
time $2^{n/(\log n)^{1/2-o(1)}}$ and polynomial space
for \textsc{Bandwidth}, \textsc{Pathwidth},
\textsc{Directed Pathwidth}, and \textsc{Interval Completion}.
To the best of our knowledge, these are the first
deterministic exact algorithms for these problems on
general graphs with running time subexponential in
the number of vertices.

We consider a more general problem of assigning elements
bijectively to the positions of a given word, subject to
constraints on their relative order and the letters they
receive. To ensure that each position is occupied by exactly
one element, we partition the elements into small
pieces. Each piece gives rise to a word. We then
check whether these words can be interleaved to
obtain the prescribed word.
Our algorithms build on the work of Tandon (2026) on
counting linear extensions and use the scalar case of the Boolean
tensor contraction theorem of OpenAI (2026).
\end{abstract}

\section{Introduction}
\label{sec:introduction}

In a vertex-ordering problem, we are given an $n$-vertex
graph $G=(V,E)$ and seek an ordering of $V$ that minimizes a given cost function.
Depending on the choice of the cost function, we obtain
a variety of classical graph problems, including \textsc{Bandwidth},
\textsc{Pathwidth}, \textsc{Cutwidth},
\textsc{Optimal Linear Arrangement}, and
\textsc{Feedback Arc Set}, to name just a few.

For many NP-hard graph problems, including \textsc{Independent Set},
\textsc{Dominating Set}, and \textsc{Max Cut}, enumerating
all subsets of vertices gives an $O^*(2^n)$-time
algorithm.\footnote{The $O^*(\cdot)$ notation suppresses
factors polynomial in the input size.}
For vertex-ordering problems, even a running time of
$O^*(c^n)$, for some constant $c$, is less immediate.
Indeed, a straightforward algorithm enumerates all $n!$
orderings of the vertices and returns one of minimum cost,
yielding a running time of $2^{O(n\log n)}$.
Nevertheless, for many such problems, including
\textsc{Pathwidth}, \textsc{Cutwidth}, and
\textsc{Optimal Linear Arrangement}, an optimal continuation
of a partial ordering can be determined knowing only the set
of vertices already placed. This observation leads to
$O^*(2^n)$-time algorithms via dynamic programming over
subsets of vertices~\cite{bodlaender}.
For some other problems, such as \textsc{Bandwidth},
however, this observation does not hold.

Even for vertex-ordering problems admitting
$O^*(2^n)$-time algorithms, improving upon this running
time has proved particularly challenging. This prompted
Bentert et al.~\cite{bentert} to initiate a
systematic study of exponential-time approximation
algorithms for vertex-ordering problems. In particular, they asked whether one can simultaneously
improve upon the running times of the best known exact
algorithms and the approximation ratios of the best known
polynomial-time algorithms.
They answered this question affirmatively for several
classical problems, including \textsc{Feedback Arc Set},
\textsc{Cutwidth}, \textsc{Optimal Linear Arrangement},
and \textsc{Pathwidth}.

The recent independent refutations of the Exponential Time
Hypothesis (ETH) by OpenAI~\cite{openai} and
Anthropic~\cite{claude} suggest a more ambitious goal.
Their results yield deterministic $2^{o(n)}$-time algorithms
for graph problems admitting polynomial-time reductions to
$k$-SAT with $O(n)$ variables, for some constant $k$.
For \textsc{3-Coloring}, the natural reduction to
\textsc{3-SAT} uses only $3n$ variables, one for each
vertex--color pair, regardless of the number of edges.

For vertex-ordering problems, the natural binary encoding
uses $\lceil\log n\rceil$ bits per vertex, hence
$\Theta(n\log n)$ variables just to specify the positions.
A running time subexponential in the number of variables
need not be subexponential in $n$.

Can we solve vertex-ordering problems in $2^{o(n)}$ time?

We answer this question in the affirmative for four
classical problems.

Our first problem is \fbox{\textsc{Bandwidth}}.
Given an undirected graph $G=(V,E)$ and a nonnegative
integer $d$, find an ordering of the vertices of $G$
in which every edge has length at most $d$.
Precisely, we seek a bijection
$\sigma\colon V\to\{1,\ldots,n\}$ with
$|\sigma(u)-\sigma(v)|\leq d$ for all $uv\in E$.
The bound $d$ is arbitrary and may depend on $n$.

This is the \emph{min-max} variant of \textsc{Optimal Linear
Arrangement}, where we minimize the sum of the edge lengths.
While \textsc{Optimal Linear Arrangement} is polynomial-time
solvable on trees~\cite{chung1984}, \textsc{Bandwidth} is
NP-hard even on trees of maximum degree three~\cite{garey1978}.

The first single-exponential-time algorithm for
\textsc{Bandwidth}, due to Feige and Kilian
(see~\cite{feige2000}), runs in $O^*(10^n)$ time
and polynomial space.
In a sequence of improvements, Cygan and
Pilipczuk~\cite{cygan2010,CyganP2012} obtained algorithms
with running times $O(4.383^n)$ and $O(9.363^n)$,
using exponential and polynomial space, respectively.

In an ordering of bandwidth at most $d$, among the
first $i$ vertices only the last $d$ can have neighbors
outside the prefix. What if we only bound the number
of such vertices, without requiring them to be among
the last $d$? This gives our second problem,
\fbox{\textsc{Pathwidth}}.
Given an undirected graph
$G=(V,E)$ and a nonnegative integer $k$, find an ordering
$v_1,\ldots,v_n$ in which, for every $i$, at most $k$ of
the first $i$ vertices have a neighbor among the remaining
vertices. Writing $P_i=\{v_1,\ldots,v_i\}$, we require
\[
    |\{v\in P_i\mid N(v)\setminus P_i\neq\emptyset\}|
    \leq k
\]
for all $i\in\{1,\ldots,n\}$.
Kinnersley~\cite{kinnersley} showed that this formulation,
known as \textsc{Vertex Separation}, is equivalent to the
usual one in terms of path decompositions.
The gap between bandwidth and pathwidth can be
arbitrarily large. A star on $n\geq 2$
vertices has pathwidth one and bandwidth $\lfloor n/2\rfloor$.

In our third problem, \fbox{\textsc{Directed Pathwidth}},
we are given a directed graph $G=(V,E)$ and replace $N(v)$
in the above definition by the set $N^-(v)$ of in-neighbors
of $v$. Replacing each undirected edge by two oppositely
directed arcs gives \textsc{Pathwidth} as a special case.

Subset dynamic programming solves both problems in
$O^*(2^n)$ time. For \textsc{Pathwidth}, Suchan and
Villanger~\cite{suchan} improved this to $O^*(1.9657^n)$.
Kitsunai et al.~\cite{kitsunai} subsequently gave an
$O(1.89^n)$-time algorithm for \textsc{Directed Pathwidth},
improving the bound for the undirected case as well.
Bentert et al.~\cite{bentert} obtained a $2$-approximation
for \textsc{Directed Pathwidth} in time $O(1.66^n)$.

Replacing the maximum over all prefixes in the definition
of \textsc{Pathwidth} by a sum leads to our fourth problem,
\fbox{\textsc{Interval Completion}}. Given an undirected
graph $G=(V,E)$ and a nonnegative integer $k$, can we
turn $G$ into an interval graph by adding at most $k$
edges? An interval graph is the intersection graph of
a family of closed intervals on the real line.

The problem is also known in the literature in its
equivalent formulations as \textsc{Minimum Profile} and
\textsc{Sum Cut}~\cite{gutin,bodlaender}.
Bodlaender et al.~\cite{bodlaender} gave algorithms
running in $O^*(2^n)$ time and space, or in $O^*(4^n)$
time and polynomial space.
From the point of view of parameterized algorithms,
Bliznets et al.~\cite{bliznets} gave a subexponential-time
algorithm running in $k^{O(\sqrt{k})}n^{O(1)}$ time.
Since $k$ can be quadratic in $n$, this does not yield
a subexponential running time in the number of vertices.

Our main result is the following.

\begin{theorem}
\label{thm:main}
The \textsc{Bandwidth}, \textsc{Pathwidth}, \textsc{Directed Pathwidth} and \textsc{Interval Completion} problems can be solved in polynomial
space and deterministic time
\[
    2^{O\left(
        \frac{n(\log\log n)^{2+\gamma}}
             {\sqrt{\log n}}
    \right)}
    = 2^{o(n)},
\]
where $\gamma=1/\log_2((1+\sqrt{5})/2)\approx 1.44042$.
\end{theorem}

To the best of our knowledge, these are the first
deterministic exact algorithms for the four problems
on general graphs with running time subexponential
in the number of vertices.
In particular, this answers a question of
Cygan~\cite{cyganOpen}, who asked whether \textsc{Bandwidth}
can be solved in $O^*(4^n)$ time.

All four results follow from a common algorithmic
framework for finding orderings of elements subject to
constraints on their relative order and the letters
they receive from a prescribed word.
We give a more general statement of our result in
Section~\ref{sec:framework}.

\subsection{Overview of our approach}
\label{sec:overview}

\subparagraph{Ordering with prescribed letters.} We illustrate the approach with \textsc{Pathwidth}.

Let $G=(V,E)$ be an undirected graph on $n$ vertices
and let $k$ be an integer with $0\leq k<n$.
We introduce the vertices of $G$ one at a time, in
some order to be determined. Once we have introduced a vertex $v$ and all its
neighbors, we may forget $v$.
Our goal is to have at most $k+1$ vertices present
at any time.

Suppose that $G$ has pathwidth at most $k$. Fix
an ordering witnessing this.
We first introduce the first $k+1$ vertices in this
ordering. Before introducing each subsequent vertex,
we forget one of the $k+1$ vertices currently present.
Since at most $k$ of these vertices have a neighbor
outside the current prefix, we can always forget
at least one of them. After the last introduction, we forget
the remaining $k+1$ vertices.

Thus, we can fix the sequence of introductions and
removals in advance, knowing only $n$ and $k$.

For each vertex $v$, let $s_v$ and $e_v$ denote its
introduction and removal, respectively. Then $e_v$ must be preceded by $s_v$
and by $s_u$ for each neighbor $u$ of $v$.
We assign the letters $\mathtt{S}$ and $\mathtt{E}$ to
$s_v$ and $e_v$, respectively, and seek a linear extension
of the resulting partial order spelling the word
\[
    R=\mathtt{S}^{k+1}
    (\mathtt{E}\mathtt{S})^{n-k-1}
    \mathtt{E}^{k+1}.
\]
As an example, for $n=5$ and $k=2$, we get $R=\mathtt{SSSESESEEE}$.

More generally, we wish to assign $N$ elements
bijectively to the positions of a given word $R$,
subject to constraints on their relative order and
the letters they receive.
We allow an alphabet of polylogarithmic size and
$N(\log N)^{O(1)}$ local constraints, each involving
a constant number of elements.
For certain types of comparisons, including ordinary
precedence constraints, we can afford quadratically
many of them. This is crucial for our applications
to dense graphs.

For \textsc{Directed Pathwidth}, we simply replace
neighbors by in-neighbors. For \textsc{Interval Completion},
we let the sequence vary and count the introductions
preceding each removal. In \textsc{Bandwidth}, when $d$
exceeds $n/(\log n)^4$, we arrange the positions in rows
following Cygan and Pilipczuk~\cite{CyganP2012} and use
the row numbers as letters. All four reductions use $O(n)$
elements, even on dense graphs. For smaller $d$, we
guess the vertices near the boundaries of consecutive
blocks of positions and solve each block separately.

\medskip

\subparagraph{Describing a feasible ordering.} Specifying the exact position of every element
requires $\Theta(N\log N)$ bits.
We show that a description of only $O(N\log\log N)$
bits suffices to determine whether a feasible
ordering exists.

Fix a feasible ordering (unknown to the algorithm).
We first identify a short list of comparisons sufficient
to verify the constraints. Our main observation is that
we can partition the elements into small sets, called
\emph{pieces}, and give each element an interval of
possible positions. Whenever two elements in different
pieces occur in a comparison on the list, their intervals
are disjoint.

We choose one reference position per piece. Represent
position $i$ by the binary expansion of $i-1$, using
the same number of bits for all positions. For each
element we specify the first bit, if any, at which its
position differs from the reference position.
For example, let $N=10$ and suppose that the reference
position is $3$, whose binary code is $\mathtt{0010}$.
If the first difference occurs at the second bit
from the left, the code must be of the form
$\mathtt{01**}$. Thus, the element must occupy one
of the positions $5,6,7,8$.

Since there are only $O(\log N)$ possible choices
for the first differing bit, we can specify the
interval of each element using $O(\log\log N)$ bits.

The intervals determine the relative order of any
two elements from different pieces that we need
to compare. Within each piece, we order the elements
consistently with the remaining comparisons and read
their letters in this order. This gives one word
per piece.

We then check whether these words can be interleaved
to obtain $R$ while placing each element within its
interval.

We divide $R$ into consecutive blocks according to the
first few bits of the position codes. Fix a piece and
a block that does not contain its reference position.
All positions in the block first differ from the reference
position at the same bit. Hence, any interval of the
piece that meets the block contains it entirely.

We split the word of each piece $P$ into fragments
according to the blocks to which its elements are
assigned. For each fragment, we record its letters.
If the corresponding block contains the reference
position of $P$, we also record the interval of
each element in the fragment.

We guess the lists of fragments and check whether the
words of the pieces can be split to produce these lists.
Independently, we check whether the fragments of each
block can be interleaved to form its substring of $R$,
respecting the recorded intervals.
A witness for the first test matches elements to occurrences
of letters in the fragments. A witness for the second matches
these occurrences to positions. Composing the two bijections
gives the desired ordering.
The entire description takes $O(N\log\log N)$ bits.

\subparagraph{Counting valid descriptions.} A feasible ordering may admit several valid descriptions,
and a valid description may represent several feasible
orderings. Since we seek just one ordering, it suffices
to test whether the number of valid descriptions is
positive.

Enumerating all descriptions would still take too
much time. We could count the valid descriptions
by inclusion--exclusion over the failed checks,
but a single term might then require us to verify
as many as all the checks.

We restrict the sum to sets of at most $2N$ failed
checks. The contributions of descriptions failing
between $1$ and $2N$ checks still cancel.
We use sparse parity tests to eliminate the
contributions of the remaining invalid descriptions.
By working modulo a suitable power of two, we need
to verify only $O(N\log\log N)$ failures per term.

We distribute the checks among groups of elements.
The cost of evaluating the resulting sums by Boolean
tensor contraction depends on how much information
the groups exchange. We show that
$S=O(N(\log\log N)^{2+\gamma})$ bits suffice.
The Boolean tensor contraction theorem of
OpenAI~\cite[Theorem~D.1]{openai} then gives a running
time of $2^{O(S/\sqrt{\log S})}$ and polynomial space.

\subsection{Related work}
Tandon~\cite{tandon} recently showed how to count the
linear extensions of a partial order on $n$ elements in
deterministic subexponential time and polynomial space.
We adapt his techniques for reducing many comparisons
to a short list and for checking the resulting descriptions
by sparse parity tests.

The main difference lies in how we enforce bijectivity.
Following Kangas et al.~\cite[Section~3, Eq.~(5)]{kangas},
Tandon first allows several elements to occupy the same
position. Replacing the occupied positions by their ranks
preserves all comparisons. With unit weights and unrestricted
positions, the number of assignments into a set of positions
therefore depends only on its cardinality. The number of linear extensions can then be
recovered by inclusion--exclusion.

When the letters are prescribed, two sets of positions
of the same size may admit different numbers of
assignments. For example, in our reduction for
\textsc{Pathwidth} with $k=0$ and $n\geq 2$, we have
$R=(\mathtt{SE})^n$.
If we use only positions~$1$ and~$2$, there is exactly
one assignment, with all introductions at position~$1$
and all removals at position~$2$.
If we use only positions~$2$ and~$3$, no assignment
is possible, as every vertex would have to be removed
before it is introduced.

Tandon's weighted grid theorem~\cite[Section~2]{tandon}
allows the positions available to each element $x$ to
be specified by $k_x$ disjoint intervals. For a circuit
of linear size, it requires
$\sum_x\log(1+k_x)=O(n\log\log n)$.
In the above example, each introduction is restricted
to the odd positions and each removal to the even ones.
Specifying these sets directly requires $n$ singleton
intervals per element, giving a sum of $2n\log(n+1)$.

Both algorithms use a maximum spanning tree. Tandon uses
a canonical tree to count assignments consistent with a
given description. We use the tree to partition the elements
into pieces and choose their reference positions, leaving
the exact positions to the interleaving step. Since we
only seek a feasible ordering, we need not give it a
unique description.

A special case of our problem arises in the study
of order-incomplete data~\cite[Appendix~A]{amarilli2017}.
Given a labeled partial order and a word $R$, we ask
whether there is a linear extension spelling $R$.
Amarilli and Paperman~\cite{amarilli2018} study a
related problem, where the sequence of labels must
belong to a fixed regular language. In our setting,
the target word is part of the input.

\section{Preliminaries and algorithmic framework}
\label{sec:framework}
We use standard graph notation.
For a positive integer $n$, let $[n]=\{1,\ldots,n\}$.
We write \(\log\) for \(\log_2\).

For an undirected graph $G=(V,E)$ and a vertex
$v\in V$, let $N(v)$ denote the set of neighbors
of $v$ and let $N[v]=N(v)\cup\{v\}$ denote its
closed neighborhood.
For a directed graph $G=(V,E)$, let
$N^-(v)=\{u\in V:(u,v)\in E\}$ denote the set
of in-neighbors of $v$.

\subparagraph{The ordering problem.}
In the formulation of \textsc{Pathwidth} in
Section~\ref{sec:overview}, we sought an ordering
satisfying precedence constraints and spelling a given
word. We use the following generalization.

\begin{center}
\setlength{\fboxsep}{6pt}
\fbox{%
\begin{minipage}{\dimexpr\linewidth-2\fboxsep-2\fboxrule\relax}
\textsc{Ordering with Prescribed Letters}\\
\textbf{Input:} A set $X$ of $N$ elements, a word
$R=R_1\cdots R_N$ over an alphabet $\Sigma$, and a
collection $\mathcal{C}$ of constraints.\\
\textbf{Output:} A bijection $\pi\colon X\to[N]$
satisfying all constraints in $\mathcal{C}$, or a report
that no such bijection exists.
\end{minipage}%
}
\end{center}

For each element $x\in X$, we call $\pi(x)$ its position
and $R_{\pi(x)}$ the letter received by $x$.

\subparagraph{Constraints.}
We specify constraints either individually or in families.

\begin{itemize}

    \item \emph{Local constraints.}
    A local constraint involves a constant number of
    elements and depends only on their relative order
    and the letters they receive.
    We also allow comparisons with a constant number
    of fixed positions of $R$, including tests for
    equality.

    \item \emph{Families of comparisons.}
    A set $A\subseteq X\times X$ specifies the
    precedence constraints
    \[
        \pi(x)\leq\pi(y)
        \qquad\text{for all }(x,y)\in A.
    \]
    For distinct $x$ and $y$, this simply requires
    $x$ to precede $y$.

\end{itemize}

Table~\ref{tab:constraints} gives examples of the
constraints used in our algorithms. Here, $i$ denotes
a fixed position of $R$, and $T$ is the set of triples
of letters encoding the two inputs and the corresponding
output of a Boolean gate.

\begin{table}[htbp]
\centering
\caption{Examples of local constraints and families
of comparisons.}
\label{tab:constraints}
\renewcommand{\arraystretch}{1.2}
\begin{tabular}{@{}ll@{}}
\hline
\textbf{Constraint} & \textbf{Example} \\
\hline
\multicolumn{2}{@{}l}{\emph{Local constraints}} \\
Prescribed letter
    & $R_{\pi(x)}=\mathtt{S}$ \\
Fixed position
    & $\pi(x)=i$ \\
Restricted positions
    & $\pi(x)\in\{i,i+1\}$ \\
Upper bound
    & $\pi(x)\leq i$ \\
Lower bound
    & $i\leq\pi(y)$ \\
Boolean gate
    & $(R_{\pi(x)},R_{\pi(y)},R_{\pi(z)})\in T$ \\
\hline
\multicolumn{2}{@{}l}{\emph{Families of comparisons}} \\
Precedence
    & $\pi(x)<\pi(y)$ \\
\hline
\end{tabular}
\end{table}

Precedence constraints are a special case of local
constraints. We treat them separately: our algorithm supports up to $N^2$ precedence constraints,
but only $N(\log N)^{O(1)}$ other local constraints.

In our reduction for \textsc{Pathwidth}, a graph with
$n$ vertices and $m$ edges gives rise to $2n$ elements
and $2n$ local constraints specifying their letters.
The $n+2m$ precedence constraints form a single family
of comparisons, even when $m=\Theta(n^2)$.

We assume that the input has size polynomial in $N$
and that the local constraints and comparisons can be
evaluated in polynomial time by fixed algorithms.
For each local constraint, we enumerate all injective
assignments of its distinct elements to positions.
Since each constraint involves only a constant number
of elements, this takes polynomial time. For each constraint, we construct a Boolean table
indexed by the letters of the elements, their relative
order, and the outcomes of comparisons with fixed
positions. Initially, all entries are set to false.
For each assignment satisfying the constraint, we
set the corresponding entry to true.

Using the scalar case of the Boolean tensor contraction
theorem of OpenAI~\cite[Theorem~D.1]{openai}, we obtain
the following result.

\begin{theorem}
\label{thm:framework}
Consider an instance of the ordering problem on $N$
elements with an alphabet of polylogarithmic size,
$N(\log N)^{O(1)}$ local constraints, and at most
$N^2$ precedence constraints.
We can find a feasible ordering or determine that
none exists deterministically in time
\[
    2^{O\left(
        \frac{N(\log\log N)^{2+\gamma}}
             {\sqrt{\log N}}
    \right)}
\]
and polynomial space, where $\gamma$ is as in
Theorem~\ref{thm:main}.
\end{theorem}

For \textsc{Pathwidth}, \textsc{Directed Pathwidth},
and \textsc{Interval Completion}, the bounds in
Theorem~\ref{thm:main} follow by applying
Theorem~\ref{thm:framework} to instances with $O(n)$
elements. For \textsc{Bandwidth} with $d>n/(\log n)^4$,
we first reduce the number of constraints as described
in Section~\ref{sec:bandwidth}.
For smaller bandwidth bounds, we give a direct algorithm
using $2^{O(n/\log n)}$ time and polynomial space.

Section~\ref{sec:algorithm} describes the algorithm,
with \textsc{Pathwidth} as a running example.
We prove Theorem~\ref{thm:framework} in
Section~\ref{sec:analysis} and treat the other three
problems in Section~\ref{sec:applications}.

\section{The algorithm}
\label{sec:algorithm}

\subsection{Pathwidth as a running example}
\label{sec:pathwidth}

Let $G=(V,E)$ be an undirected graph on $n$ vertices
and let $0\leq k<n$ be an integer.
For each vertex $v\in V$, we use two elements $s_v$
and $e_v$ for the introduction and removal of $v$,
respectively.
Set $X=\{s_v,e_v\mid v\in V\}$ and
\[
    R=\mathtt{S}^{k+1}
    (\mathtt{E}\mathtt{S})^{n-k-1}
    \mathtt{E}^{k+1}.
\]

We seek a bijection $\pi\colon X\to[2n]$ satisfying
the following constraints.

\begin{itemize}
    \item \emph{Local constraints.}
    For every $v\in V$, we require
    \[
        R_{\pi(s_v)}=\mathtt{S}
        \qquad\text{and}\qquad
        R_{\pi(e_v)}=\mathtt{E}.
    \]

    \item \emph{Comparisons.}
    For every $v\in V$, we require
    \[
        \pi(s_u)<\pi(e_v)
        \qquad\text{for all }u\in N[v].
    \]
\end{itemize}

We may forget a vertex only after introducing it and
all its neighbors. The comparisons define a partial
order on $X$. We seek a linear extension spelling $R$.

\begin{lemma}
\label{lem:pathwidth}
The graph $G$ has pathwidth at most $k$ if and only
if the above instance admits a feasible ordering.
\end{lemma}

\begin{proof}
We call a vertex \emph{present} if it has been
introduced but has not yet been forgotten.

Suppose that $G$ admits a vertex ordering
$v_1,\ldots,v_n$ of width at most $k$.
Each prefix of this ordering contains at most $k$
vertices with a neighbor outside it. Thus, whenever
$k+1$ vertices are present, we can forget at least
one of them.

We first introduce $v_1,\ldots,v_{k+1}$.
Before introducing each subsequent vertex, we forget
a vertex whose neighbors have all been introduced.
Finally, we forget the remaining $k+1$ vertices
in any order. This gives a feasible ordering
spelling $R$.

Conversely, given a feasible ordering $\pi$, we order
the vertices as they are introduced in $\pi$.
By the form of $R$, at most $k$ vertices are present
just before each introduction. These include all
previously introduced vertices with a neighbor yet
to be introduced. Thus, $G$ has pathwidth at most $k$.
\end{proof}

The resulting instance has $N=2n$ elements and uses
only two letters. We use one local constraint per
element to specify its letter. Each vertex contributes
one comparison and each edge contributes two, giving
a single family of $n+2|E|$ comparisons.

A binary search on $k$ allows us to compute the
pathwidth of $G$ using $O(\log n)$ calls to the
decision algorithm.

We use this instance to illustrate the algorithm for
the general ordering problem of Section~\ref{sec:framework}.

\subsection{Certifying comparisons}
\label{sec:comparisons}

For the rest of this section and in Section~\ref{sec:analysis}, let
\[
    L=\lceil\log(N+2)\rceil,\qquad
    \lambda=\lceil\log(2L)\rceil.
\]
We allow an alphabet of size at most $2^a$ and at most
$N2^a$ local constraints, where $\lambda\leq a\leq L^{1/4}$
is an integer. 
Throughout, we assume that $N$ is sufficiently large.
Smaller instances can be solved by exhaustive search.

Specifying an ordering of $N$ elements takes
$\Theta(N\log N)$ bits. By adapting Tandon's
method~\cite[Section~2]{tandon}, we can record
the outcomes of all comparisons needed to check
the constraints using only $O(Na)$ bits.

\subparagraph{Reducing the number of comparisons.}
In \textsc{Pathwidth}, we may forget $v$ once we
have introduced all vertices in $N[v]$. If we know
which vertex $u\in N[v]$ is introduced last, we only
need to check that $s_u$ precedes $e_v$.

We use a similar idea to reduce the number of
comparisons. Let $A$ be the union of all families
of comparisons. We require
\[
    \pi(x)\leq\pi(y)
    \qquad\text{for all }(x,y)\in A.
\]
We discard pairs of the form $(x,x)$, which impose
no restriction.
For each $x\in X$, let
\[
    A(x)=\{y\in X\mid (x,y)\in A\}.
\]

We call an element $x$ \emph{heavy} if $|A(x)|>L^2$.
If no element is heavy, we have $|A|\leq NL^2$.
Otherwise, let $x$ be the last heavy element in a
feasible ordering $\pi$ and let $i=\pi(x)$. For every heavy element
$z$ and every $y\in A(x)$, we have
\[
    \pi(z)\leq i\leq\pi(y).
\]
These bounds imply that $\pi(z)\leq\pi(y)$ for
every heavy element $z$ and every $y\in A(x)$.
Thus, we can remove all such pairs $(z,y)$ from $A$.

Let $\mathcal{C}$ denote the collection of local
constraints. Algorithm~\ref{alg:reduce} summarizes
the procedure. At each guess, we branch over all
possible choices.

\begin{algorithm}[!htb]
\caption{Reducing the number of comparisons}
\label{alg:reduce}
\algtext*{EndWhile}
\algtext*{EndIf}
\algtext*{EndFunction}
\begin{algorithmic}[1]
\Function{Reduce}{$X,A,\mathcal{C}$} \Comment{Phase~1}
    \While{some element is heavy}
        \State $U\gets\{z\in X\mid |A(z)|>L^2\}$
        \State \textbf{guess} $(x,i)\in U\times[N]$
        \State $Y\gets A(x)$
        \State $\mathcal{C}\gets\mathcal{C}
            \cup\{\pi(z)\leq i\mid z\in U\}
            \cup\{i\leq\pi(y)\mid y\in Y\}$
        \State $A\gets A\setminus(U\times Y)$
    \EndWhile
    \State keep only the tightest upper and lower bounds per element
    \State $\mathcal{C}\gets\mathcal{C}
        \cup\{\pi(x)\leq\pi(y)\mid (x,y)\in A\}$
    \State \Return \Call{Pin}{$X,\mathcal{C}$}
\EndFunction
\Statex
\Function{Pin}{$X,\mathcal{C}$} \Comment{Phase~2}
    \State $d(x)\gets|\{C\in\mathcal{C}\mid x\text{ occurs in }C\}|$
        for each $x\in X$
    \State $P\gets\{x\in X\mid d(x)>(2^a+L^2)L^2\}$
    \State \textbf{guess} an injection $\rho\colon P\to[N]$ \Comment{one guess per element}
    \State $\mathcal{C}\gets\mathcal{C}[\pi(x)\gets\rho(x)\text{ for }x\in P]$
    \If{some fully assigned constraint is false}
        \State \Return \textsc{Reject}
    \EndIf
    \State remove all fully assigned constraints from $\mathcal{C}$
    \State \Return $(\rho,\mathcal{C})$
\EndFunction
\end{algorithmic}
\end{algorithm}

\smallskip
\noindent\emph{Correctness.}
Fix a feasible ordering $\pi$. In each iteration of
\textsc{Reduce}, choosing the last heavy element $x$ in
$\pi$ and $i=\pi(x)$ preserves $\pi$. Here $i$ serves
only as a bound. In \textsc{Pin}, we choose $\rho=\pi|_P$.
The elements of $P$ are now \emph{pinned}, i.e., they
remain in the ordering at their assigned positions.

Conversely, any ordering extending $\rho$ and satisfying
the remaining constraints is feasible, since the bounds
imply all comparisons removed by \textsc{Reduce}.

\smallskip
\noindent\emph{Number of branches.}
The sets $Y$ chosen by \textsc{Reduce} are pairwise
disjoint. Indeed, $U$ can only shrink, and we remove
$U\times Y$ in each iteration. As $|Y|>L^2$, there
are at most $N/L^2$ iterations.

When we call \textsc{Pin}, we have at most $2N$ bounds
and $NL^2$ remaining comparisons. Since each constraint
involves a constant number of elements,
\[
    |P|(2^a+L^2)L^2
    \leq \sum_{x\in X} d(x)
    = O(|\mathcal{C}|)
    = O(N(2^a+L^2)).
\]
Thus $|P|=O(N/L^2)$. The $O(N/L^2)$ guesses take
$O(L)$ bits each, giving $2^{O(N/L)}$ branches.

\subparagraph{Comparing nearby elements.}
Fix a branch. We form an undirected graph $H$ on $X$
by joining any two distinct elements occurring together
in a local constraint. To make $H$ connected, we also
join consecutive elements in a fixed ordering of $X$.
Let $\delta(x,y)$ denote the distance between $x$
and $y$ in $H$, and let $D_x$ be the set of fixed
positions occurring in local constraints involving $x$,
including its own position if $x$ is pinned.

By the bound on occurrences, $H$ has maximum degree
$2^{O(a)}$ and $|D_x|=2^{O(a)}$ for every $x\in X$.
If we later pin $x$ to position $i$, we add $i$ to
$D_x$ and leave $H$ unchanged.

If $x$ and $y$ are close in $H$, we can specify $y$
relative to $x$ using few bits. Indeed, for a given $x$,
at most $2^{O(ar)}$ elements lie within distance $r$
of $x$, for $r\geq 1$.
For each $x\in X$, we list the elements of $X$ in
nondecreasing order of their distance from $x$, breaking
ties by identifier. To specify $y$ relative to $x$, we
encode its rank in this list with a self-delimiting
binary code.
This takes $O(1+a\delta(x,y))$ bits and, since the
list has length $N$, at most $O(L)$ bits.

We need the relative order of the endpoints of every
edge of $H$. We handle comparisons with fixed positions
in the next subsection.

\subparagraph{Short comparison lists.}
One comparison can certify many others. Once we know
that $z$ precedes $y$, we can certify that $x$ precedes
$y$ by checking that $x$ precedes $z$.

For instance, in \textsc{Pathwidth}, suppose $s_w$
precedes $e_v$. To show that $s_u$ also precedes $e_v$,
it suffices to show that $s_u$ precedes $s_w$.

We apply this argument recursively, reversing the
direction of comparison at each step. For an ordering
$\pi$, write
\[
    x\preceq_i y
    \quad\Longleftrightarrow\quad
    \begin{cases}
        \pi(x)\leq\pi(y), & \text{if $i$ is even},\\
        \pi(x)\geq\pi(y), & \text{if $i$ is odd}.
    \end{cases}
\]

In round $i=0,\ldots,b-1$, each element $x$ has a list
$E_i(x)$ of at most $16u_i$ elements and a possibly
undefined pointer $p_i(x)$. We choose $b$ and $u_i$
below. The lists and pointers represent the comparisons
\begin{equation}
\label{eq:comparison-entries}
    x\preceq_i y
    \quad\text{for }y\in E_i(x),
    \qquad
    p_i(y)\preceq_i y
    \quad\text{if }p_i(y)\text{ is defined}.
\end{equation}
Every element in $E_i(x)$, as well as $p_i(x)$ if
defined, must be at distance at most $2^i$ from $x$
in $H$.
The lists and pointers form a \emph{comparison table}.

To certify $x\preceq_0 y$, we call \textsc{Query}$(x,y,0)$
in Algorithm~\ref{alg:comparisons}. If $z=p_i(y)$, the
recursive call tests $z\preceq_{i+1}x$, i.e., $x\preceq_i z$.
Together with $z\preceq_i y$, this gives $x\preceq_i y$.
We write $\bot$ for an undefined pointer.

A negative answer means only that the table fails to
certify the comparison. For distinct $x$ and $y$, we
therefore query both $x\preceq_0 y$ and $y\preceq_0 x$
and require exactly one positive answer.

\subparagraph{Constructing the comparison table.}
We need a short table that answers all our queries.
To bound its length, we account for the distance
between the elements in each stored comparison.

\begin{lemma}
\label{lem:comparison-table}
For every ordering $\pi$ respecting the fixed positions,
there exists a comparison table consistent with $\pi$
that, after pinning at most $\lfloor N/L^2\rfloor$
additional elements, correctly answers all comparisons
between adjacent elements of $H$.

The table can be described using $O(Na)$ bits.
Moreover, letting $e_i$ denote the total number of
list entries and defined pointers in round $i$, we have
\[
    \sum_{i=0}^{b-1}2^i e_i\leq 37N.
\]
For any comparison table, every comparison certified
by the table holds in every ordering respecting the
pins and all comparisons stored in the table.
\end{lemma}

\begin{proof}
Fix an ordering $\pi$ respecting the pins.
We use \textsc{BuildTable} only to prove existence.

\begin{algorithm}[!htb]
\caption{Certifying comparisons}
\label{alg:comparisons}
\algtext*{EndIf}
\algtext*{EndFor}
\algtext*{EndFunction}
\begin{algorithmic}[1]
\Function{Query}{$x,y,i$} \Comment{certify $x\preceq_i y$}
    \If{$i=b$}
        \State \Return $[x,y\text{ are both pinned and }x\preceq_b y]$
    \EndIf
    \If{$y\in E_i(x)$}
        \State \Return \textbf{yes}
    \EndIf
    \If{$p_i(y)=\bot$}
        \State \Return \textbf{no}
    \EndIf
    \State \Return \Call{Query}{$p_i(y),x,i+1$}
\EndFunction
\Statex
\Function{BuildTable}{$\pi,H$} \Comment{given the ordering $\pi$}
    \State $A_{-1}\gets X,\quad A_0\gets X$
    \For{$i=0,\ldots,b-1$}
        \State $A_{i+1}\gets\emptyset$
        \State $E_i(y)\gets\emptyset,\quad p_i(y)\gets\bot$ for each $y\in X$
        \For{$x\in A_i$ in reverse order under $\preceq_i$}
            \State $U\gets\{y\in A_{i-1}\mid x\preceq_i y,\ \delta(x,y)\leq 2^i,\ p_i(y)=\bot\}$
            \If{$|U|\leq 16u_i$}
                \State $E_i(x)\gets U$
            \Else
                \State $A_{i+1}\gets A_{i+1}\cup\{x\}$
                \State $p_i(y)\gets x$ for each $y\in U$
            \EndIf
        \EndFor
    \EndFor
    \State pin each $x\in A_{b-1}$ at $\pi(x)$
    \State \Return $(E_i,p_i)_{i=0}^{b-1}$
\EndFunction
\end{algorithmic}
\end{algorithm}

By construction, all stored comparisons agree with $\pi$.

Consider a true comparison $x\preceq_i y$ with
$x\in A_i$, $y\in A_{i-1}$, and $\delta(x,y)\leq 2^i$.
If $y\notin E_i(x)$, we must have set $p_i(y)$ when
processing $x$ or earlier. The reverse scan gives
\[
    x\preceq_i p_i(y)\preceq_i y.
\]
Moreover, $p_i(y)\in A_{i+1}$ and, by the triangle
inequality,
\[
    \delta(p_i(y),x)
    \leq \delta(p_i(y),y)+\delta(y,x)
    \leq 2^{i+1}.
\]
The recursive query is therefore true and satisfies
the same conditions in round $i+1$. Pinning all
elements of $A_{b-1}$ suffices to certify every true
comparison between adjacent elements of $H$. Indeed,
if the recursion reaches the last round, both elements
are pinned since $A_b\subseteq A_{b-1}$.

Conversely, fix any table and an ordering respecting
the pins and the comparisons in~\eqref{eq:comparison-entries}.
We show by backward induction that every positive answer
is correct. In round $b$, a positive answer follows from
the pinned positions. In earlier rounds, it follows
either from a list entry or, by induction, from the
recursive answer together with the comparison stored
by the pointer.

How should we choose $u_i$ and $b$?
In round $i$, we charge $2^i$ per entry, the maximum
distance allowed. As this cost doubles in each round,
reducing the upper bound on the number of list entries
by a factor of four halves the upper bound on their
total cost. Since each list contains at most $16u_i$
elements, we aim to maintain
\begin{equation}
\label{eq:active-elements}
    |A_i|\leq\frac{N}{4^i u_i}.
\end{equation}
Let $u_{-1}=4$ and $u_0=1$, so that
\eqref{eq:active-elements} holds initially.

Each element added to $A_{i+1}$ receives pointers
from more than $16u_i$ elements of $A_{i-1}$. Each
element has at most one pointer per round, so
\[
    |A_{i+1}|
    \leq\frac{|A_{i-1}|}{16u_i}
    \leq\frac{N}{4^{i+1}u_{i-1}u_i}.
\]
Thus, choosing
\[
    u_{i+1}=u_{i-1}u_i
\]
establishes~\eqref{eq:active-elements} by induction.

The lists have total cost at most
\[
    \sum_{i=0}^{b-1}2^i\cdot16u_i|A_i|
    \leq 16N\sum_{i\geq0}\frac{1}{2^i}
    =32N.
\]
The pointers have total cost at most
\[
    N+\sum_{i=1}^{b-1}2^i|A_{i-1}|
    \leq N+4N\sum_{i\geq1}\frac{1}{2^i}
    =5N.
\]
This gives the claimed bound of $37N$.

Choose $b$ so that $b-1$ is the least nonnegative
integer $i$ with $u_i\geq L^2$. By~\eqref{eq:active-elements},
$|A_{b-1}|\leq N/L^2$.

The numbers $\log_4 u_i$ for $i\geq0$ are the
Fibonacci numbers $0,1,1,2,3,5,\ldots$.
Thus, for $\varphi=(1+\sqrt{5})/2$, we have
\[
    \varphi^b=\Theta(\log L)
    \qquad\text{and}\qquad
    2^b=\Theta(\lambda^\gamma),
\]
where $\gamma=1/\log\varphi$.
The choice of $b$ also gives $u_i<L^4$ for all $i<b$.

We store the elements of each list in increasing order
of their identifiers, encoding each relative to the owner
of the list. We encode pointers similarly. With list
lengths in unary and one bit per pointer indicating
whether it is defined, the total description length is
\[
    O\left(Nb+a\sum_{i=0}^{b-1}2^ie_i\right)
    =O(Na),
\]
as $b=O(\log\lambda)$ and $a\geq\lambda$.
\end{proof}

The construction in Lemma~\ref{lem:comparison-table}
uses the unknown ordering $\pi$ to prove that a short
table exists. The algorithm considers all tables meeting
the size and distance bounds, regardless of how they
arise. We can guess the additional pinned elements and
their positions in $2^{O(N/L)}$ time.

\subsection{Finding a bijection}
\label{sec:bijection}

We seek a bijection $\pi\colon X\to[N]$ respecting the
stored comparisons and assigning each element its
specified letter.

Consider \textsc{Pathwidth} on a triangle with $k=1$.
The prescribed word is $\mathtt{SSESEE}$. If we allowed
several elements to share a position, we could place
all introductions at the first position and all removals
at the last, satisfying every comparison. Yet no bijection
works. All three introductions must precede the first
removal, and the word allows only two.

We partition $X$ into small sets called \emph{pieces}
and give each element an interval of possible positions.
Whenever the table compares elements in different pieces,
their intervals are disjoint. The intervals then determine
the outcome of each such comparison. We need only order
the elements within each piece and interleave the resulting
orders to obtain $R$, respecting the intervals.

\subparagraph{One reference position per piece.}
Represent position $i\in[N]$ by the $L$-bit binary
expansion of $i-1$, with leading zeros as needed.
Fix a reference position $r$. For $i\ne r$, take the
prefix of the representation of $i$ ending at the first
bit where it differs from that of $r$. For $i=r$, take
the entire representation.
The \emph{cell} of $i$ is the interval of all positions
in $[N]$ with this prefix. In particular, the cell
of $r$ is $\{r\}$. We write the defining prefix followed
by stars, even if restricting positions to $[N]$
determines further bits.

For instance, with reference position \texttt{001},
both \texttt{010} and \texttt{011} lie in the cell
\texttt{01*}. The cell does not distinguish the two
positions, but it does tell us that both follow \texttt{000}.

Suppose two positions agree on their first $j$ bits
and differ at bit $j+1$. If each reference agrees with
its position on the first $j$ bits, both cells fix bit
$j+1$ and are therefore disjoint.

We specify one reference position per piece by an
element $y\in X$, called its \emph{source}, and an
index in $D_y$. The source $y$ may lie outside the piece.

We represent a piece $P$ by a list $(x_1,\ldots,x_t)$
of its elements, with $x_1$ called its \emph{root}.
Since naming $z$ relative to $x$ takes $O(1+a\delta(x,z))$
bits, we define
\[
    C(P)=1+\delta(x_1,y)
    +\sum_{j=1}^{t-1}\delta(x_j,x_{j+1}).
\]

\begin{lemma}
\label{lem:pieces}
Fix a comparison table satisfying the size and distance
bounds of Lemma~\ref{lem:comparison-table} and a bijection
$\pi$ respecting the pins.
By pinning at most $1+\lfloor N/L^2\rfloor$
additional elements, we can partition $X$ into pieces
and choose their reference positions such that
\begin{enumerate}
    \item $|P|\leq L^2$ for every piece $P$ and
    $\sum_P C(P)\leq 77N$,
    \item the cells of any two elements in different
    pieces compared in the table are disjoint, and
    \item for every $x\in X$ and $i\in D_x$, the cell
    of $\pi(x)$ lies entirely before or after $i$,
    or consists of $i$ alone.
\end{enumerate}
\end{lemma}

\begin{proof}
Let $G$ be the union of the fixed spanning path of $H$
and the set of unordered pairs of distinct elements
compared in the table. By the bounds on the table entries,
\[
    \sum_{xy\in E(G)}\delta(x,y)
    \leq N-1+\sum_{i<b}2^i e_i
    \leq 38N.
\]

Give each edge $xy$ weight equal to the length of the
longest common prefix of $\pi(x)$ and $\pi(y)$.
Let $T$ be a maximum spanning tree of $G$. For each
edge $xy$ of weight $j$ in $G$, every edge on the path
from $x$ to $y$ in $T$ has weight at least $j$.

\smallskip
\noindent\emph{Bounding the size of the pieces.}
To bound the piece sizes, root $T$ arbitrarily and
process it bottom-up. At each vertex, add one to the
sum of the numbers received from its children. If the
result is at least $L^2$ or the vertex is the root,
pin the vertex and pass zero to its parent, if any.
Otherwise, pass the result to its parent.

Let $Y$ consist of the vertices selected in this way.
Each selected vertex, except possibly the root,
accounts for at least $L^2$ previously uncounted
vertices. Thus,
\[
    |Y|\leq 1+\lfloor N/L^2\rfloor,
\]
and every component of $T-Y$ has fewer than $L^2$
vertices.

\smallskip
\noindent\emph{Choosing the reference positions.}
To choose the reference positions, start with each
vertex in a component of its own. For $y\in Y$, give
its component reference position $\pi(y)$ with source
$y$. Each remaining vertex $x$ with $D_x\neq\emptyset$
proposes a position in $D_x$ sharing a longest common
prefix with $\pi(x)$. The weight of the proposal is
the length of this prefix.

Process the edges of $T$ and the proposals together
in nonincreasing order of weight, breaking ties in a
fixed order.
\begin{itemize}
    \item When processing a proposal of $x$, check
    whether the component of $x$ has a reference
    position. If it has none, assign it the proposed
    position with source $x$.
    \item When processing an edge, merge its two
    components unless both already have reference
    positions. Retain the reference position and its
    source, if any.
\end{itemize}

Once a component has a reference position, its vertices
keep that reference position through all subsequent
merges. Since $T$ is connected and its root has a
reference position, every final component has exactly one.

\smallskip
\noindent\emph{Partitioning the components.}
A component with source outside $Y$ forms a single piece
rooted at its source. For a component with source $y\in Y$,
take $\{y\}$ and each branch at $y$ as separate pieces
with reference position $\pi(y)$. Root each branch at
the neighbor of $y$ it contains. Every nonsingleton
piece lies in a component of $T-Y$.

Consider the moment when all edges and proposals of
weight at least $j$ have been processed. Let $C$ be a
component of the forest consisting of the edges of $T$
of weight at least $j$. The positions of all vertices
in $C$ agree on their first $j$ bits, as do all
reference positions assigned within $C$ so far.

If $C$ consists of several current components, each
already has a reference position. Indeed, each is
incident to an edge along which we declined to merge
because both endpoints already had reference positions.

Consider an edge $xy$ of $G$ of weight $j$ whose
endpoints lie in different pieces. By the choice of
$T$, they lie in the same component $C$ of this forest.
If they are already in different components of our
construction, both reference positions agree with the
respective positions on the first $j$ bits. Otherwise,
they separate only when we split a component at some
$y'\in Y$ on their tree path. Their common reference
position $\pi(y')$ then also agrees on these bits.
In either case their cells are disjoint.

For $i\in D_x$, let $j$ be the length of the longest
common prefix of $i$ and $\pi(x)$. After processing
weight $j$, the component of $x$ has a reference position
agreeing with $\pi(x)$ on the first $j$ bits. Indeed,
$x$ either belongs to $Y$ or has made a proposal of
weight at least $j$. If $i=\pi(x)$, the cell is a
singleton. Otherwise, it fixes the first bit at which
$i$ and $\pi(x)$ differ, so it lies entirely on one
side of $i$.

List the vertices of each piece in order of first
visit in a depth-first traversal from its root.
By the triangle inequality, the distances between
consecutive vertices sum to at most twice the total
length of the tree edges in the piece. For each piece
with an outside source, the edge joining its root to
the source is a distinct edge removed in a split.
Hence,
\[
    \sum_P C(P)
    \leq N+2\sum_{xy\in E(T)}\delta(x,y)
    \leq 77N.
\]
\end{proof}

We use the tree only to prove that such a partition
exists. To describe the partition, mark the roots and,
in increasing order of their identifiers, specify each
piece's size, its successive elements, its source and
the index of its reference position.
By Lemma~\ref{lem:pieces}, this takes $O(Na)$ bits.

For each $x$, specify its letter and cell. The positions
in $D_x$ divide $[N]$ into singletons and gaps, including
the two outer gaps. If $D_x$ is empty, the only gap is
$[N]$. Specify the gap or singleton containing the entire
cell. A pinned element must occupy its prescribed position.
There are at most $L+1$ cells and $|D_x|=2^{O(a)}$, so
this takes $O(a)$ bits per element.

\subparagraph{Interleaving the pieces.}
Order the elements of a piece $P$ by their cells,
allowing any order within a cell. The order must satisfy
every stored comparison within $P$, including those
between different cells.

Reading the letters in this order gives a word $W_P$.
Different orders within a cell may give different words.
The order defining $W_P$ may differ from the order in
which we store the elements of $P$.

Can we interleave the words $W_P$ to obtain $R$ while
placing each element in its cell? We break this question
into independent tests on short substrings of $R$.

Let $J=2^{\lfloor L/3\rfloor}$. Partition the positions
of $R$ into $J$ consecutive blocks by their first $\log J$
bits, allowing empty blocks. Also partition $X$ in a
fixed order as evenly as possible into $J$ groups.
Each group handles the pieces rooted in it and one
block of $R$.

For each piece $P$, assign its elements to blocks
intersecting their cells, in nondecreasing order
along $W_P$. Split $W_P$ whenever the block changes.
Each block thus receives at most one nonempty fragment
of $W_P$.

\begin{observation}
If a cell intersects a block that does not contain
its reference position, then it contains the entire
block.
\end{observation}

\begin{proof}
The first bit at which a position in the block
differs from the reference position lies among the
first $\log J$ bits. These bits are common to all
positions in the block.
\end{proof}

Thus, for all but one block per piece, the letters
alone specify the fragment.

For each group and block, list the fragments assigned
to the block by pieces rooted in the group, in increasing
order of their roots. Omit a piece's fragment if the
block contains its reference position. Prefix each
listed fragment with its length.

For each piece, store the omitted fragment, if any,
separately, with the cell index of each letter.
We call it an \emph{annotated fragment}. One bit per
root records whether such a fragment exists. The
reference position of the piece determines the block
to which it belongs.

For fragments without cell indices, we store only the
ordered lists of strings, omitting the identity of the
piece that produced each string. It suffices to check
that some choice of orders within the pieces and some
assignment to blocks produce exactly these lists and
the specified annotated fragments.

We store $N$ letters, at most $N$ fragment lengths
and at most $N$ cell indices. Each length and index
takes $O(\lambda)$ bits. The lengths of the $J^2$ lists
take $O(J^2L)$ bits. The total is
\[
    O(Na+N\lambda+J^2L)=O(Na).
\]

Each group performs two independent tests.
\begin{enumerate}
    \item Can the elements of the pieces rooted in
    the group be ordered and assigned to blocks so as
    to produce the specified lists and annotated
    fragments?
    \item Can the fragments assigned to the block
    be interleaved to obtain the corresponding
    substring of $R$, respecting the specified cells?
\end{enumerate}

\begin{lemma}
\label{lem:interleaving}
The two tests succeed in every group if and only if
the specified fragments can be realized by a bijection
respecting the letters, cells and all comparisons
within the pieces.
\end{lemma}

\begin{proof}
A bijection realizing the fragments witnesses both tests.

Conversely, fix a witness for each test in each group.
The first assigns elements bijectively to occurrences
of letters in the fragments. The second assigns these
occurrences bijectively to the positions of $R$.

Even identical fragments are distinguished by their
positions in the corresponding list or, for annotated
fragments, by their roots. Composing the two bijections
thus gives a bijection from $X$ to $[N]$.

For annotated fragments, the second test enforces
the cell of each letter. For every other fragment,
the observation above guarantees that each cell
contains the entire block. Hence every element occupies
a position in its cell. The interleaving preserves the
order within each fragment, and the fragments of each
piece occur in increasing order of their blocks. Thus
all comparisons within the pieces hold.
\end{proof}

\subparagraph{Verifying the remaining comparisons.}
For each nonempty table entry, including each defined
pointer, specify an integer $j\in\{0,\ldots,L\}$.
We require $j=0$ exactly when the elements lie in the
same piece. Otherwise, we claim that their positions
first differ at bit $j$.

For $j>0$, orient the comparison so that the first
element must precede the second. Write each cell as
its defining prefix followed by stars. For $h\in[L]$,
we allow the following pairs of symbols at bit $h$.
\[
\begin{array}{c|c}
    & \text{allowed pairs of symbols}\\
    \hline
    h<j & \mathtt{00},\ \mathtt{11}\\
    h=j & \mathtt{01}\\
    h>j & \text{any pair}
\end{array}
\]
These \emph{bit checks} ensure that every position in
the first cell precedes every position in the second.

To make their number independent of the table, we
reserve $16u_i$ list slots and one pointer slot per
element in round $i$, with one check for each $h\in[L]$
in each slot. Checks for empty list slots, undefined
pointers and entries with $j=0$ pass automatically.
Empty slots only index the checks and take no space.

We perform one further check for each local constraint.
The specified gaps and singletons determine the order
of its elements relative to the fixed positions.
For each pair of distinct elements in the constraint,
we query the table in both directions and require
exactly one positive answer. We treat repeated occurrences
of the same element as equal. If the answers give an
inconsistent order, the check fails. Otherwise, we look
up the outcome of the constraint for this order, the
specified letters and the reported comparisons with
fixed positions, as in Section~\ref{sec:framework}.
We call these \emph{constraint checks}.

\subparagraph{Valid descriptions.}
A \emph{description} consists of the comparison table
with the values of $j$, the ordered lists defining the
pieces, their sources and reference indices, the letters
and cells, the information concerning fixed positions,
the lists of strings and the annotated fragments.
A description must meet the size and format requirements
above and pass both interleaving tests. It does not
include witnesses for these tests. A description is
\emph{valid} if it also passes all bit and constraint
checks.

\begin{lemma}
\label{lem:descriptions}
There are $2^{O(N/L)}$ branches, each with a fixed
collection of $M$ checks on descriptions of $O(Na)$
bits, where $2N<M\leq N2^{O(a)}$.
The instance admits a feasible bijection if and only
if some branch admits a valid description.
\end{lemma}

\begin{proof}
The guesses in the previous subsection and the additional
pins of Lemma~\ref{lem:pieces} take $O(N/L)$ bits in all.

Each of the $O(N)$ nonempty table entries needs
$\lceil\log(L+1)\rceil=O(\lambda)$ additional bits
for $j$, bringing the description length to $O(Na)$
bits. The number of bit checks is
\[
    NL\sum_{i=0}^{b-1}(16u_i+1)=NL^{O(1)},
\]
since $u_i<L^4$ and $b=O(\log\lambda)$.
As $u_0=1$, round zero alone contributes $17NL$
bit checks. Including the constraint checks, we
obtain $2N<M\leq N2^{O(a)}$.

Fix a feasible bijection $\pi$. By
Lemmas~\ref{lem:comparison-table} and \ref{lem:pieces},
some branch admits a table and a partition into pieces
with the required properties. Reading the elements in
the order of $\pi$ gives the words and fragments, so
both interleaving tests succeed.

For each stored comparison between different pieces,
the two cells are disjoint and nonempty. Neither defining
prefix can therefore be a prefix of the other. Both
cells fix the first bit at which they differ. Recording
its index as $j$ makes all bit checks pass. The table
correctly answers every query needed to check the local
constraints, so all constraint checks pass as well.

Conversely, fix a valid description.
By Lemma~\ref{lem:interleaving}, we obtain a bijection
respecting the letters, cells and all comparisons
within the pieces.
Each cell lies in the reported gap or is the reported
singleton, so the bijection respects all pins and all
reported comparisons with fixed positions.

The bit checks enforce the stored comparisons between
different pieces. Hence every stored comparison holds.
By Lemma~\ref{lem:comparison-table}, every positive
answer to a comparison query is correct. The constraint
checks therefore ensure that all local constraints hold.
The bounds imposed when reducing the families imply
all removed comparisons, so the bijection satisfies
the original instance.
\end{proof}

A feasible bijection may admit several valid descriptions,
and a valid description may represent several feasible
bijections. For the decision problem, we need only test
whether the number of valid descriptions is positive.

\subsection{Counting valid descriptions}
\label{sec:counting}

Fix a branch of the algorithm. Each description uses
$O(Na)$ bits and is valid if it passes all $M\leq N2^{O(a)}$
checks. Let $Z$ be the number of valid descriptions.

We could compute $Z$ by inclusion--exclusion over the
failed checks, but a single term might then require us
to verify as many as $M$ failures.

To limit this number to $O(Na)$, we combine truncated
inclusion--exclusion with short parity tests, following
Tandon~\cite[Section~3]{tandon}.
Assuming the Boolean tensor contraction theorem,
Wu and Wang~\cite[Sections~5.1--5.4]{wuWang2026} used
related parity tests to count feedback vertex sets
of each size.

\subparagraph{Descriptions with few failures.}

Consider a description failing exactly $w$ checks.
By inclusion--exclusion, its contribution to $Z$ is
\[
    \sum_{j=0}^{w}(-1)^j\binom{w}{j}
    =
    \begin{cases}
        1 & \text{if } w=0,\\
        0 & \text{otherwise}.
    \end{cases}
\]

Restricting the sum to subsets of at most $2N$ failed
checks gives
\[
    W(w)=\sum_{j=0}^{2N}(-1)^j\binom{w}{j}
    =
    \begin{cases}
        1 & \text{if } w=0,\\
        0 & \text{if } 1\leq w\leq 2N,\\
        \binom{w-1}{2N} & \text{if } w>2N.
    \end{cases}
\]
Indeed, for $w>0$, fix a failed check and pair subsets
differing only in whether they contain it. The two
contributions cancel. The only unpaired subsets consist
of exactly $2N$ other failed checks, and each contributes
one.

Thus every valid description still contributes one,
and every invalid description failing at most $2N$
checks contributes zero. We use parity tests to eliminate
the contributions of descriptions failing more than
$2N$ checks.

\subparagraph{Descriptions with many failures.}

A \emph{parity test} is a subset of the $M$ checks.
A description passes if it fails an even number of
checks in the subset. In particular, every valid
description passes every parity test.

For a sequence $\mathcal{T}$ of parity tests, let
$\Phi(\mathcal{T})$ be the sum of $W(w)$ over the
descriptions passing every test in $\mathcal{T}$,
where $w$ counts the failures of each description.
The difference
\[
    \Phi(\mathcal{T})-Z
\]
is the total contribution of the remaining invalid
descriptions and hence a nonnegative integer.

Since there are at most $2^{O(Na)}$ descriptions
and
\[
    W(w)\leq \binom{M+2N}{2N}
    \leq
    \left(\frac{e(M+2N)}{2N}\right)^{2N}
    =2^{O(Na)},
\]
we may fix a sufficiently large integer constant
$c$ and set $B=cNa$ so that
$\Phi(\emptyset)\leq 2^B$.

We construct a sequence of $3B$ parity tests, each
reducing the total contribution of the remaining
invalid descriptions by at least a constant factor.

Partition the $M$ checks in a fixed order into
$D=\lceil M/N\rceil$ blocks $I_1,\ldots,I_D$ of size
at most $N$. Each test uses at most one check per block.

To limit how often a check occurs, list the checks
in $\mathcal{T}$ in test order and, within each test,
in block order. Let $F(\mathcal{T})$ consist of the
checks in the last $N$ entries of this list, or in the
whole list if it is shorter. We temporarily exclude
these checks.

This explains the cutoff of $2N$ in inclusion--exclusion.
Every invalid description with positive contribution
fails more than $2N$ checks. Even after excluding $N$
checks, more than $N$ of its failed checks are available.

We write $(\mathcal{T},T)$ for the sequence obtained
by appending $T$ to $\mathcal{T}$. Only the test chosen
in each round of Algorithm~\ref{alg:tests} contributes
to the list of checks.
We enumerate the candidates block by block,
choosing either no check or one available check
from each block.

\begin{algorithm}[!htb]
\caption{Choosing the parity tests}
\label{alg:tests}
\algtext*{EndIf}
\algtext*{EndFor}
\algtext*{EndFunction}
\begin{algorithmic}[1]
\Function{ChooseTests}{$M,N,B$}
    \State $\mathcal{T}\gets\emptyset$
    \For{$k=1,\ldots,3B$}
        \State $U\gets[M]\setminus F(\mathcal{T})$ \Comment{available checks}
        \State $s\gets+\infty$
        \For{$T\subseteq U$ with $|T\cap I_j|\leq 1$ for all $j\in[D]$} \Comment{in lexicographic order}
            \State $v\gets\Phi(\mathcal{T},T)$
            \If{$v<s$}
                \State $(s,T_k)\gets(v,T)$
            \EndIf
        \EndFor
        \State $\mathcal{T}\gets(\mathcal{T},T_k)$
    \EndFor
    \State \Return $\mathcal{T}$
\EndFunction
\end{algorithmic}
\end{algorithm}

\begin{lemma}
\label{lem:parity}
In each iteration, the chosen test $T$ satisfies
\[
    \Phi(\mathcal{T},T)-Z
    \leq
    \frac34\bigl(\Phi(\mathcal{T})-Z\bigr).
\]
\end{lemma}

\begin{proof}
Pad each block with dummy checks to size $N$.
Independently for each block, pick one of its checks
uniformly at random. If it is neither a dummy nor a
temporarily excluded check, include it in the test
with probability $1/2$.

Fix an invalid description of positive contribution
passing all tests in $\mathcal{T}$. Let $f_i$ count
its available failed checks in block $i$. By the
choice of cutoff, $\sum_{i=1}^{D}f_i>N$.
The probability that we pick no available failed
check is
\[
    \prod_{i=1}^{D}\left(1-\frac{f_i}{N}\right)
    \leq
    \exp\left(-\frac{\sum_{i=1}^{D}f_i}{N}\right)
    <\frac1e<\frac12.
\]

If we pick at least one such check, the description
fails the test with probability exactly $1/2$. Indeed,
fix all other choices. Including the check and
excluding it are equally likely and give opposite
parities.

Thus the description fails the random test with
probability at least $1/4$. By linearity of expectation,
some test eliminates at least a quarter of the total
contribution of the remaining invalid descriptions.
Since we try all possible tests, the one minimizing
$\Phi(\mathcal{T},T)$ does at least as well.
\end{proof}

After $3B$ iterations, we have
\[
    0\leq \Phi(\mathcal{T})-Z
    \leq 2^B\left(\frac34\right)^{3B}<1.
\]
By integrality, $\Phi(\mathcal{T})=Z$. The choice of tests
is deterministic and requires no knowledge of $Z$.

At least $N$ other entries separate consecutive
occurrences of a check in the list. Since there are
at most $3BD$ entries, each check occurs in at most
\[
    1+\left\lfloor\frac{3BD}{N+1}\right\rfloor
    =2^{O(a)}
\]
tests. The same bound holds if we replace the next
chosen test by any current candidate.

Each block offers at most $N+1$ choices, including
the empty choice. Hence the total number of evaluations
of $\Phi$ is at most
\[
    1+3B(N+1)^D
    =2^{O(DL)}
    =2^{o(N/L)},
\]
where the last equality follows from
$D=2^{O(a)}$ and $a\leq L^{1/4}$.
We enumerate candidates one at a time and keep only
the chosen tests, the current candidate and the best
candidate so far. Apart from evaluating $\Phi$, this
takes polynomial space.

\subparagraph{Evaluating the score.}

To evaluate $\Phi(\mathcal{T})$, pad $\mathcal{T}$ with
empty tests to length $3B$. Every description passes
an empty test, so $\Phi(\mathcal{T})$ is unchanged.

Suppose a description fails $f$ checks in a given test.
Multiplying the identity of Tandon~\cite[Section 3.3]{tandon}
by two to avoid fractions gives
\[
    2+\sum_{j=1}^{f}\binom{f}{j}(-2)^j
    =1+(1-2)^f
    =
    \begin{cases}
        2 & \text{if } f \text{ is even},\\
        0 & \text{if } f \text{ is odd}.
    \end{cases}
\]

The left-hand side is a sum over all subsets of the
failed checks in the test. The empty subset has weight
$2$, and each nonempty subset of size $j$ has weight
$(-2)^j$.

For instance, if a test contains exactly two failed
checks, the four subsets contribute
\[
    2-2-2+4=2,
\]
as required for even parity.

To express $2^{3B}\Phi(\mathcal{T})$ as a weighted
sum over all descriptions, make the following
independent choices for each description.
\begin{enumerate}
    \item Choose a subset of at most $2N$ failed
    checks, giving each chosen check weight $-1$.
    \item For each parity test, choose a subset
    of its failed checks, giving each chosen check
    weight $-2$ and the empty subset weight $2$.
\end{enumerate}
We multiply the weights of these choices. Each
selection of a failed check gives a \emph{request}
to verify that the check fails. Occurrences of the
same check in different tests give distinct requests.

Summing over the first choice gives $W(w)$. Each
parity test contributes a factor of two if the
description passes it and zero otherwise.

Although each test contains few checks, the total
number of requests over all tests may be too large.
To limit this number, we compute modulo
\[
    Q=2^{4B+1}.
\]
Since
\[
    0\leq 2^{3B}\Phi(\mathcal{T})
    \leq 2^{4B}<Q,
\]
the residue uniquely determines the desired value.
Each request in a parity test contributes a factor
of $-2$, so terms with more than $4B$ such requests
vanish modulo $Q$. This leaves at most
\[
    2N+4B=O(Na)
\]
requests per term.

In a fixed order, distribute the $M$ checks and
the $3B$ parity tests as evenly as possible among
the $J$ groups, assigning each test to a single group.

For a group $g$, let $r_g$ denote the number of
requests of the first type assigned to it, $t_g$
the number of requests in its parity tests, and
$z_g$ the number of its parity tests in which the
empty subset is chosen. Its contribution is
\[
    F_g=(-1)^{r_g}(-2)^{t_g}2^{z_g}.
\]

We call a description together with a choice of failed
checks as above a \emph{term} if
\[
    \sum_{g=1}^{J}r_g\leq 2N,
    \qquad
    \sum_{g=1}^{J}t_g\leq 4B.
\]

\begin{lemma}
\label{lem:counting}
For every sequence $\mathcal{T}$ of $3B$ parity
tests considered by the algorithm, we have
\[
    2^{3B}\Phi(\mathcal{T})
    \equiv
    \sum_{\text{terms}}
    \prod_{g=1}^{J} F_g
    \pmod{Q}.
\]
Each term contains $O(Na)$ requests, and each
check occurs in at most $2^{O(a)}$ parity tests.
\end{lemma}

Since we multiply all scores by the same factor
$2^{3B}$, we can compare their least nonnegative
residues directly. After the last iteration, we
divide the resulting integer by $2^{3B}$ to obtain
$Z$.

\subsection{Local verification}
\label{sec:local}

Fix a branch and a sequence $\mathcal{T}=(T_1,\ldots,T_{3B})$
of parity tests considered by the algorithm.
By Lemma~\ref{lem:counting}, it suffices to evaluate
\[
    \sum_{\text{terms}}\prod_{g=1}^{J}F_g
    \pmod{Q}.
\]

A group's requests and the parity tests assigned to it
determine its contribution $F_g$.
The difficulty is to verify the description and check
that every request concerns a failed check, using little
communication among the $J$ groups. Each message is
available to its sender and recipient. To count each term
exactly once, we require that it uniquely determine all
the data and messages available to the groups.

\subparagraph{Verifying the requests.}

Each element, check and parity test is assigned to one
of the $J$ groups.

For each of its elements $x$, a group stores the letter,
cell index, position relative to $D_x$, comparison lists
and pointers, and the value of $j$ for each nonempty
entry. It records whether $x$ is the root of a piece.
For each root, it also stores the source and the index
of the reference position of the piece, together with a
bit indicating whether the piece has an annotated fragment.

Verifying a request may require information from other
groups. For instance, to verify that a bit check fails,
a group may need a particular bit of the cells of two
elements belonging to different groups.

To obtain information about an element $x$, a group
asks the group containing $x$. We call the question
together with its answer a \emph{read}.

We identify a request by a pair $(k,p)$, where $p$
is the index of a check and
\begin{itemize}
    \item $k=0$ if the check is selected in the
    truncated inclusion--exclusion formula, and
    \item $k>0$ if the check is selected in the
    parity test $T_k$, in which case $p\in T_k$.
\end{itemize}
The group responsible for $p$ in the first case and
for $T_k$ in the second performs the reads needed to
evaluate the check. We fix their order as follows.
\begin{itemize}
    \item For a bit check at bit $h$, first read the
    corresponding table entry. If it is empty, the check
    passes automatically. Otherwise, the same read also
    returns $j$ and the symbol at bit $h$ of the cell of
    the element storing the entry. If $j=0$ or $h>j$, the
    check passes automatically. In all other cases, read
    the corresponding symbol of the other element and
    compare the two symbols in the required order.

    \item For a constraint check, first read the letter
    and position relative to $D_x$ of each distinct
    element $x$ in order of first occurrence. Then query
    the comparison table in both directions for every
    pair of distinct elements, in a fixed order.
\end{itemize}

A query asking whether $y$ belongs to $E_i(x)$ returns
yes or no. A query for $p_i(y)$ returns an element or
a null symbol. In the last round, the positions of
the pinned elements are public.

For each possible request $(k,p)$, the responsible
group accepts either no reads or exactly the prescribed
sequence ending in a failed check. We number the reads
of each request consecutively from one, regardless of
recipient. We record a read within a group exactly once.

The request and the preceding answers uniquely determine
the next read, if any. We follow the prescribed order
even if we detect a failure earlier. We reject missing,
additional or repeated read numbers and reads with
invalid request indices.

The answering group verifies each answer against the
information stored for the corresponding element.
We verify reported cell symbols below, as this also
requires the reference position of the piece.

We need no separate list of requests. Since we have
already evaluated local constraints involving no
elements, every remaining check starts with a read.
Thus a request $(k,p)$ is made if and only if its
first read is present.

Each group $g$ determines $r_g$ and $t_g$ by counting
the first reads it performs for each type of request.
It obtains $z_g$ by counting its parity tests with no
reads. Hence it can compute
\[
    F_g=(-1)^{r_g}(-2)^{t_g}2^{z_g}
\]
locally.

\subparagraph{Collecting the pieces.}

To verify a piece and perform the first interleaving
test, the group containing its root needs information
about all its elements. If each element sent its
information directly to the root, naming the root for
each element could cost $\Theta(N\log N)$ bits in total.

We use the order in which the elements of a piece
$P=(x_1,\ldots,x_t)$ are stored to build a binary
tree. Take $x_1$ as the root, split the remaining
list into two consecutive halves and apply the same
procedure recursively to each half. If the halves
differ in size, give the extra element to the left half.

For instance, in $P=(x_1,\ldots,x_7)$, the children
of $x_1$ are $x_2$ and $x_5$, responsible for the
lists $(x_2,x_3,x_4)$ and $(x_5,x_6,x_7)$, respectively.

Each element other than the root collects the information
of its subtree and sends it to its parent, indicating
whether it is a left or a right child. The root thus
receives the information of the entire piece.

For an element $x$, this information comprises the
data stored for $x$ and all distinct pairs $(h,z)$ for
which a read concerning $x$ returned the symbol
$z\in\{0,1,\mathtt{*}\}$ at bit $h$ of its cell.
We list the pairs in increasing order of $h$ and
reject conflicting answers for the same bit.

For each $x$, its group accepts at most one list per
side. Each list must be nonempty and start with its
sender. In Algorithm~\ref{alg:collect}, $U$ and $V$
are the left and right lists, respectively, with a
missing list taken to be empty. Each element carries
the information described above.

\begin{algorithm}[!htb]
\caption{Collecting the pieces}
\label{alg:collect}
\algtext*{EndIf}
\algtext*{EndFunction}
\begin{algorithmic}[1]
\Function{Collect}{$x,U,V$}
    \If{$|U|-|V|\notin\{0,1\}$}
        \State \Return \textsc{Reject}
    \EndIf
    \State $W\gets(x)\circ U\circ V$ \Comment{concatenation}
    \If{$|W|>L^2$}
        \State \Return \textsc{Reject}
    \EndIf
    \If{$x$ is marked as a root}
        \State \Return $W$ \Comment{piece rooted at $x$}
    \EndIf
    \State send $W$ with its left or right label to exactly one parent
\EndFunction
\end{algorithmic}
\end{algorithm}

The group containing the root recovers each element's
cell from its cell index and the reference position
of the piece. It checks all reported symbols against
these cells, as well as the positions relative to the
sets $D_x$ and the prescribed pins.

The group also verifies the comparison table of each
element $x$ in the piece, including entries that no
request has read. In round $i$, the list $E_i(x)$
must contain at most $16u_i$ elements in strictly
increasing order of their identifiers. Each element
on the list and the pointer $p_i(x)$, if defined,
must be at distance at most $2^i$ from $x$ in $H$.

For each nonempty entry, the group checks that $j=0$
if and only if the other endpoint occurs in the
recovered list. For $j>0$, the correctness of the
claimed bit is left to the bit checks.

The group performs the first interleaving test of
Section~\ref{sec:bijection} and sends the specified
lists and annotated fragments to the groups responsible
for their blocks. The presence of an annotated fragment
for a root must agree with the bit stored for that root.
Each receiving group performs the second interleaving test.

Both tests ask only whether suitable choices exist.
Neither the description nor the messages specify the
orders within pieces, the assignments to blocks or
the interleavings witnessing success.

\subparagraph{Correctness.}

Each group $g$ reports the sum of $C(P)$ over all
pieces $P$ rooted in it, the weighted number of table
entries of the elements in these pieces, and the
counts $r_g$ and $t_g$.
We require
\[
    \sum_P C(P)\leq 77N,\qquad
    \sum_{i<b}2^i e_i\leq 37N,
\]
and
\[
    \sum_{g=1}^{J}r_g\leq 2N,\qquad
    \sum_{g=1}^{J}t_g\leq 4B.
\]

All messages must have the prescribed format.
We reject missing or additional messages and
repeated message identifiers.
As with reads, we store each message within a group
only once.

\begin{lemma}
\label{lem:local-verification}
The collections of data and messages passing all
the above tests and satisfying the four bounds
are in one-to-one correspondence with the terms
of Lemma~\ref{lem:counting}.
\end{lemma}

\begin{proof}
Suppose first that all tests succeed. The lists sent
from children to parents strictly increase in length
towards the root, so the parent relation has no cycle.
Since each element other than a root has exactly one
parent, the resulting trees partition $X$.

By induction on the height of a subtree, the list
sent by its root contains exactly the elements of the
subtree and their information. The lists recovered at
the marked roots, together with the lists of strings
and the annotated fragments, therefore determine a
description.

The first reads uniquely determine the requests.
For each request, the responsible group verifies the
entire sequence of reads, while the answering groups
check their answers against the stored information.
The groups responsible for the pieces also verify the
reported cell symbols. Thus every request concerns a
failed check. Together with the four bounds, this gives
a term.

Conversely, fix a term. Its description determines
the data stored for each element, all lists of strings
and all annotated fragments. Since the evaluation
order is fixed and the description determines every
answer, each request determines a unique sequence
of reads.

In a recovered list of length $t$, the first element
must be the root. The condition on the subtree sizes
forces the left subtree to contain the next
$\lfloor t/2\rfloor$ elements and the right subtree
to contain the rest. Applying this argument recursively
determines the entire tree and hence all messages used
to collect the piece.

The term also determines the four reported quantities.
It therefore gives exactly one collection of data and
messages passing all tests.
\end{proof}

\subparagraph{From local verification to tensor contraction.}

To evaluate the sum in Lemma~\ref{lem:counting} using a
Boolean tensor network, encode each group's private
information as a binary string. For each ordered pair
of groups, encode the messages they exchange as binary
strings. Each bit is thus available to one or two groups.
We describe the encoding and bound its length in the
next subsection.

We enumerate the lengths of these strings and the
four quantities reported by each group. We call this
information the \emph{public data}. Since there are
$O(J^2)$ strings, each of polynomial length, the public
data requires
\[
    O(J^2L)=o(N/L)
\]
bits.

Fix a choice of public data satisfying the four
bounds, and let $\xi$ be an assignment to the
remaining bits. For each group $g$, let
\[
    F_g(\xi)=
    \begin{cases}
        (-1)^{r_g}(-2)^{t_g}2^{z_g}
        & \text{if all its local tests succeed},\\
        0 & \text{otherwise}.
    \end{cases}
\]
Each group also verifies its four reported quantities
and the prescribed encoding of its strings.

With a unique encoding for each collection of data and
messages, Lemmas~\ref{lem:counting} and
\ref{lem:local-verification} give
\begin{equation}
\label{eq:tensor-sum}
    2^{3B}\Phi(\mathcal{T})
    \equiv
    \sum_{\text{public data}}
    \sum_{\xi}
    \prod_{g=1}^{J}F_g(\xi)
    \pmod{Q}.
\end{equation}

To express the inner sum as a tensor contraction,
construct a bipartite graph with a vertex on the left
for each group and a vertex on the right for each bit
of $\xi$. Join each bit to the groups that have access
to it.

The tensor of a group $g$ evaluates $F_g$ on
its incident bits.
The tensor of a private bit returns one for
either value. The tensor of a shared bit returns
one if its two incident bits agree and zero
otherwise.

For instance, if two groups share a bit $v$ and have
private bits $u$ and $w$, respectively, the contraction is
\[
\begin{aligned}
    &\sum_{u,v_1,v_2,w}
    F_1(u,v_1)\,[v_1=v_2]\,F_2(v_2,w)\\
    &\qquad =
    \sum_{u,v,w}F_1(u,v)F_2(v,w),
\end{aligned}
\]
where all variables range over $\{0,1\}$.

Each assignment $\xi$ corresponds to exactly one edge
assignment satisfying all equality constraints. Hence
the contraction equals the inner sum of~\eqref{eq:tensor-sum}.

Let $s$ be the total string length for the chosen
public data. The network has at most $J+s$ vertices
and $2s$ edges. The degree of each group vertex equals
the number of bits of $\xi$ available to that group.

We bound the size and maximum degree of the network in
Section~\ref{sec:communication} and the cost of evaluating
its tensors in Section~\ref{sec:running-time}.

\subsection{Bounding the communication}
\label{sec:communication}

\begin{lemma}
\label{lem:communication}
Every term admits a unique encoding using
\[
    s=O(Na^2\lambda^\gamma)
\]
bits in total, of which at most $N^{2/3+o(1)}$
bits are available to any one group.
\end{lemma}

\begin{proof}
Fix a sequence of parity tests and consider a term
with
\[
    m=\sum_{g=1}^{J}(r_g+t_g)
    \leq 2N+4B=O(Na)
\]
requests. We count each shared bit only once in the total.

\subparagraph{Encoding the messages.}

Each group encodes its private information as described in the
preceding subsections, listing its elements in increasing
order of their identifiers. For each root $x$, we encode
its source by its rank in the list of elements ordered
by distance from $x$ in $H$. For fragments without cell indices
we keep a separate list for each ordered pair of groups, as in
Section~\ref{sec:bijection}.

For each of the other messages, we must specify both its
contents and the elements it concerns. Naming one of the $N$
elements directly costs $\Theta(\log N)$ bits, too much to pay
for every occurrence.

Following Tandon~\cite[Section~4.1]{tandon}, we encode the
messages separately for each ordered pair of groups. To
exploit short distances in $H$, we sort the possible messages
by distance and encode the gaps between those actually
exchanged.

Each message is identified by two elements $x,y$ and the
additional information in the last column of the following
table.
\[
\begin{array}{l|c|c|l}
    \text{Message} & x & y & \text{Additional information}\\
    \hline
    \text{Read}
    & \text{First element}
    & \text{Element read}
    & (k,p)\text{ and read number}\\
    \text{Subtree list}
    & \text{Child}
    & \text{Parent}
    & \text{Left or right}\\
    \text{Annotated fragment}
    & \text{Root}
    & \text{Source}
    & \text{Reference index}
\end{array}
\]

For a bit check, $x$ stores the table entry. For a constraint
check, $x$ is the first element of the local constraint. Thus
the check index $p$ determines $x$.

Each identifier determines an ordered pair of groups. The
group responsible for $(k,p)$ reads from the group containing
$y$. A subtree list goes from the child's group to its
parent's group. An annotated fragment goes from the root's
group to the group responsible for the block containing the
reference position. The source $y$ and the reference index
determine this position.

For each ordered pair of groups, we list all possible message
identifiers in nondecreasing order of $\delta(x,y)$, breaking
ties in a fixed order. For reads we include only indices with
$k=0$ or with $k\in[3B]$ and $p\in T_k$. We allow up to
$c_0(b+1)$ reads per request for a sufficiently large constant
$c_0$. We can construct the lists in polynomial time from the
instance, the branch and the parity tests alone.

In each list, we mark the positions of the messages actually
exchanged. We visit the marked positions in increasing order
and record successive differences, starting at zero. For
instance, we encode the positions $3,4,9,12$ by $3,1,5,3$.

Let $h_e$ be the difference for message $e$ and let
$d(e)=\delta(x,y)$. We write $h_e$ in binary, prefixing one
zero for each bit except the first. This takes
$2\lfloor\log h_e\rfloor+1$ bits. We append the message
contents, encoding each bit $z$ by $1z$ and ending the message
with a single zero.

For a subtree list, the identifier already gives the first
element, namely the child. We encode each subsequent element
relative to its predecessor and each table entry relative to
the element storing it, as in Section~\ref{sec:comparisons}.
For each element, we first specify the number of reported cell
symbols. This length field takes $O(\lambda)$ bits since there
are at most $L$ such symbols. We then list the pairs $(h,z)$
in increasing order of $h$, using $O(\lambda)$ bits per pair.

We claim that the message identifiers take
\begin{equation}
\label{eq:message-cost}
    O\left(N+a\sum_e(d(e)+1)\right)
\end{equation}
bits in total.

For a fixed pair $x,y$ there are at most $2^{O(a)}$ possible
message identifiers. Indeed, each element is the first element
of at most $2^{O(a)}$ checks, each check occurs in at most
$2^{O(a)}$ parity tests, and each occurrence requires $O(b+1)$
reads. For a subtree list there are two choices, left and
right, and for an annotated fragment there are
$|D_y|=2^{O(a)}$ possible reference indices.

Since $H$ has maximum degree $2^{O(a)}$, the number of
possible identifiers of distance at most $d$ across all lists
is at most
\[
    N2^{c'a(d+1)}
\]
for some constant $c'$.

Consider the $h_e$ consecutive positions ending at the
identifier of $e$. Since each list is ordered by distance, all
these positions correspond to identifiers of distance at most
$d(e)$. The intervals are disjoint within each list, so
\begin{equation}
\label{eq:gap-bound}
    \sum_{e:\,d(e)=d}h_e
    \leq N2^{c'a(d+1)}.
\end{equation}

Using $\log t\leq t$ for $t>0$, we obtain
\[
    \log h_e
    \leq (c'a+1)(d(e)+1)
    +\frac{h_e}{2^{(c'a+1)(d(e)+1)}}.
\]
By~\eqref{eq:gap-bound}, the sum of the second
terms is at most
\[
    \sum_{d\geq 0}
    \frac{N2^{c'a(d+1)}}{2^{(c'a+1)(d+1)}}
    =N,
\]
proving~\eqref{eq:message-cost}.

In applying~\eqref{eq:message-cost}, we count the additive
$O(N)$ bits once and charge $O(a(d+1))$ bits to each message
of distance $d$.

\subparagraph{Total communication.}

By Lemma~\ref{lem:descriptions}, the description takes $O(Na)$
bits, including the contents of all fragments. Each piece $P$
contributes at most one annotated fragment. Its root $x$ and
source $y$ satisfy $1+\delta(x,y)\leq C(P)$, so the total cost
of these identifiers in~\eqref{eq:message-cost} is
$O(a\sum_P C(P))=O(Na)$.

A bit check for a table entry in round $i$ reads at most two
elements, each within distance $2^i$ of the element storing
the entry.

For a constraint check, let $x$ be the first element of the
local constraint. All other elements of the constraint are
adjacent to $x$ in $H$. Following a pointer in round $j$ moves
one of the two elements being compared by at most $2^j$ steps
in $H$. Thus at the start of round $i$ both are within
distance
\[
    1+\sum_{j=0}^{i-1}2^j=2^i
\]
of $x$.

In either case, a question and its answer in round $i$ take
$O(a2^i)$ bits. Both groups know $x$ from the identifier and
can specify the elements relative to $x$. Even a pointer
returned in this round leads to an element within distance
$2^{i+1}$ of $x$.

Each local constraint involves a constant number of elements,
so each request needs only a constant number of reads per
round. We count the initial reads of letters and positions in
round zero. Summing over the $m$ requests and
using~\eqref{eq:message-cost} for the identifiers gives
\[
    O\left(N+ma\sum_{i=0}^{b-1}2^i\right)
    =O(N+ma2^b)
\]
bits in total, including the additive $O(N)$ term.

One copy of the lists of all pieces takes $O(Na)$ bits before
we include the symbols returned by reads. Each requested bit
check contributes at most two pairs $(h,z)$ specifying the
cell symbols at the requested bit. Each pair takes
$O(\lambda)$ bits, so one copy of the lists with these symbols
takes $O((N+m)a)$ bits.

The same bound holds for all messages sent between any two
consecutive levels of the binary trees used to collect the
pieces.

Consider a vertex $x$ with left and right subtree lists $U$
and $V$, respectively. Its own list is the concatenation
\[
    (x),U,V.
\]
To encode the children relative to $x$ and the remaining
elements relative to their predecessors, we count distances
between consecutive elements in
\[
    (x),U
    \qquad\text{and}\qquad
    (x),V.
\]
Both lists are subsequences of the original list. By the
triangle inequality, the sum of the distances in the two lists
is at most twice the corresponding sum in the original list.

At any fixed depth, the subtree lists are disjoint consecutive
sublists of the pieces. Hence the distances between
consecutive elements in these lists sum to at most
$\sum_P C(P)=O(N)$. Including the information stored for each
element gives $O((N+m)a)$ bits per depth.

Each piece contains at most $L^2$ elements, and a child's
subtree contains at most half the elements of its parent's
subtree. Thus the trees have height $O(\log L)=O(\lambda)$,
and collecting all pieces takes $O((N+m)a\lambda)$ bits.

\[
\begin{array}{l|l}
    \text{Information} & \text{Number of bits}\\
    \hline
    \text{Description and fragments}
        & O(Na)\\
    \text{Verifying the requests}
        & O(N+ma2^b)\\
    \text{Collecting the pieces}
        & O((N+m)a\lambda)
\end{array}
\]

Since $m=O(Na)$ and $2^b=\Theta(\lambda^\gamma)$ with
$\gamma>1$, the three contributions sum to
\[
\begin{aligned}
    s
    &=O(Na+ma2^b+(N+m)a\lambda)\\
    &=O(Na^2\lambda^\gamma).
\end{aligned}
\]

\subparagraph{Communication per group.}

To bound the communication of a single group, we can use the
simpler estimate of $O(L)$ bits for each element identifier
and each gap between successive message identifiers. Since
$J=\Theta(N^{1/3})$, each group contains $O(N^{2/3})$
elements.

\begin{itemize}
    \item
    A group is responsible for at most $\lceil M/J\rceil$
    checks and $\lceil 3B/J\rceil$ parity tests. Since each
    test contains at most $D=\lceil M/N\rceil\leq 2^{O(a)}$
    checks and each request needs $O(b+1)$ reads, the group
    initiates at most
    \[
        O\left(
        \left(
        \left\lceil\frac{M}{J}\right\rceil
        +D\left\lceil\frac{3B}{J}\right\rceil
        \right)(b+1)\right)
        =N^{2/3+o(1)}
    \]
    reads.

    \item
    Each element sends at most one subtree list and receives
    at most two. A list contains at most $L^2$ elements, each
    with $2^{O(a)}$ table entries and at most $L$ reported
    cell symbols.

    A read concerning an element $y$ can only originate from a
    check whose first element lies within distance $2^b$ of
    $y$. By the degree bound on $H$ and the bound on the
    number of identifiers for each pair of elements, $y$
    participates in at most
    \[
        2^{O(a2^b)}=N^{o(1)}
    \]
    such reads, since
    $a2^b=O(L^{1/4}\lambda^\gamma)=o(L)$.

    Each piece root also sends at most $L^2$ letters. In
    total, the information concerning the group's elements
    takes $N^{2/3+o(1)}$ bits.

    \item
    The group's block contains at most
    \[
        \frac{2^L}{J}=O(N^{2/3})
    \]
    positions. The group therefore receives at most this many
    letters. Since each fragment is nonempty, the same bound
    holds for the number of fragments.
\end{itemize}

Each contribution is at most $N^{2/3+o(1)}$ bits. The public
data is fixed before each contraction and contributes no ports
to the tensor network. Counting it as well would add only
$O(J^2L)=N^{2/3+o(1)}$ bits per group.

The total number of bits available to a group is therefore at
most
\[
    N^{2/3+o(1)}<N^{3/4}
\]
for sufficiently large $N$.

The encoding is unique because we fix the order of the
elements, the lists of possible identifiers and the encoding
of each field. The groups reject invalid identifiers,
inconsistent lengths and noncanonical encodings, including any
unused trailing bits.
\end{proof}

\section{Analysis of the algorithm}
\label{sec:analysis}

\subsection{Correctness}
\label{sec:correctness}

Fix a branch and let $Z$ denote the number of valid
descriptions in this branch. By Lemma~\ref{lem:descriptions},
it suffices to compute $Z$ exactly.

Consider any sequence $\mathcal{T}$ of parity tests for which
we evaluate $\Phi(\mathcal{T})$, including those used to score
candidate tests. We append empty tests to bring the total to
$3B$.

Lemma~\ref{lem:local-verification} gives a bijection between
the terms of Lemma~\ref{lem:counting} and the collections of
data and messages passing all local tests and satisfying the
four global bounds. By Lemma~\ref{lem:communication}, each
collection has a unique encoding within the length bounds, so
these bounds exclude no term.

A description may admit several orders within the pieces,
several assignments of elements to blocks and several
interleavings within a block. Since the two tests ask only
whether such choices exist, their number does not affect the
multiplicity of a term.

Thus each term occurs exactly once in~\eqref{eq:tensor-sum}
with its prescribed weight. Summing the contractions over all
choices of public data gives
\[
    2^{3B}\Phi(\mathcal{T}) \pmod{Q}.
\]
Since
\[
    0\leq 2^{3B}\Phi(\mathcal{T})
    \leq 2^{3B}\Phi(\emptyset)
    \leq 2^{4B}<Q,
\]
the least nonnegative residue is exactly
$2^{3B}\Phi(\mathcal{T})$. The common factor $2^{3B}$
preserves the order of the scores, so we can compare the
residues directly.

By Lemma~\ref{lem:parity}, each chosen test removes at least a
quarter of the total contribution of the remaining invalid
descriptions. After $3B$ iterations,
\[
    0\leq\Phi(\mathcal{T})-Z
    \leq 2^B\left(\frac34\right)^{3B}
    =\left(\frac{27}{32}\right)^B<1.
\]
By integrality, $\Phi(\mathcal{T})=Z$.
We recover $Z$ by dividing the least nonnegative
residue by $2^{3B}$ over the integers.

By Lemma~\ref{lem:descriptions}, the instance admits a
feasible ordering if and only if $Z>0$ in some branch.

\subsection{Running time and space}
\label{sec:running-time}

For a single contraction in~\eqref{eq:tensor-sum}, fix a
branch and a sequence of parity tests considered by the
algorithm. Let
\[
    S=KNa^2\,2^b
\]
for a sufficiently large integer constant $K$. For each choice
of public data, let $s$ be the total length of the strings. By
Lemma~\ref{lem:communication} and
$2^b=\Theta(\lambda^\gamma)$, we may discard a choice if $s>S$
or if more than $\lceil N^{3/4}\rceil$ bits are incident to
any one group.

Each remaining network has at most $J+S$ vertices and $2S$
edges. Its maximum degree is at most
\[
    \lceil N^{3/4}\rceil\leq\lceil S^{9/10}\rceil
\]
for sufficiently large $N$. We compute tensor entries modulo
$Q=2^{4B+1}$, where $4B+1=O(Na)=O(S)$.

We can compute each tensor entry in $2^{O(S^{9/10})}$ time and
polynomial space. The tensor of a shared bit checks equality
and that of a private bit always returns one. At a group
vertex, all computations take polynomial time except possibly
the two interleaving tests of Section~\ref{sec:bijection}. For
these we use exhaustive search.

Each group contains at most $\lceil N/J\rceil$ elements, so it
is responsible for at most $\lceil N/J\rceil$ pieces. Since
each piece contains at most $L^2$ elements, the total number
of elements in these pieces is at most
\[
    \left\lceil\frac{N}{J}\right\rceil L^2
    =O(N^{2/3}L^2).
\]

For the first test, we try all ways of assigning each such
element a position in the word of its piece and a block. For
each assignment, we check in polynomial time whether the
orders and block assignments meet all requirements and produce
exactly the specified fragments.

For the second test, the group's block has at most
\[
    \frac{2^L}{J}=O(N^{2/3})
\]
positions. We try all ways of assigning a position in the
block to each occurrence of a letter in the incoming
fragments. We check that the positions are distinct, the
letters agree with $R$, the order within each fragment is
preserved and the prescribed cells are respected.

In both tests, each individual choice takes $O(L)$ bits.
Trying the assignments one at a time, we perform both tests in
\[
    2^{O(N^{2/3}L^3)}
    =2^{O(S^{9/10})}
\]
time and polynomial space.

Before either search we check the format and size of all
incoming data. We reject malformed encodings, lists of more
than $L^2$ elements at a piece root and collections of
fragments whose total length differs from the size of the
receiving block. The bounds therefore hold for every
assignment to the incident bits.

We can construct the network and the descriptions of the
algorithms evaluating its tensor entries in polynomial time.
We apply the scalar case of the Boolean tensor contraction
theorem of OpenAI~\cite[Theorem~D.1]{openai} with size
parameter $S$, $P_0=4B+1$ and $\ell=1$. This evaluates the
contraction deterministically in time
\[
    2^{O(S/\sqrt{\log S})}
\]
and polynomial space.

By Lemma~\ref{lem:descriptions}, there are $2^{O(N/L)}$
branches. In each branch we evaluate $\Phi$ at most
$2^{o(N/L)}$ times, as shown in Section~\ref{sec:counting}.
Each evaluation uses one contraction per choice of public
data. The number of such choices is at most
\[
    2^{O(J^2L)}=2^{o(N/L)}.
\]

Since $2^b=\Theta(\lambda^\gamma)$, we have
$S=\Theta(Na^2\lambda^\gamma)$ and $\log S=\Theta(L)$.
The total running time is therefore
\[
\begin{aligned}
    2^{O(N/L)}
    \cdot 2^{O(S/\sqrt{\log S})}
    &=
    2^{O\left(
        \frac{Na^2\lambda^\gamma}{\sqrt{L}}
    \right)}.
\end{aligned}
\]

We process branches, candidate parity tests and choices of
public data one at a time. Besides the space for one
contraction, we need only polynomial space for the chosen
parity tests, the current and best candidates, their scores
and a running sum modulo $Q$.

Taking $a=\Theta(\lambda)$ and using $L=\Theta(\log N)$ and
$\lambda=\Theta(\log\log N)$ gives the claimed running time of
\[
    2^{O\left(
        \frac{N(\log\log N)^{2+\gamma}}
             {\sqrt{\log N}}
    \right)}.
\]

\subsection{Recovering a solution}
\label{sec:recovery}

Suppose a feasible ordering exists. We fix the positions of
the elements one at a time in any order. For each element $x$,
we try the available positions $i\in[N]$ in turn.
To test whether $x$ can occupy position $i$, we add the unary
constraint $\pi(x)=i$ to the current instance and run the
decision algorithm of Section~\ref{sec:algorithm}. If the
answer is no, we remove the constraint and try the next
position. Otherwise we keep it and proceed to the next
element.

The positions fixed so far always extend to a feasible
ordering. In any such ordering, the position of the next
element is still available and would pass the test. Hence at
least one choice succeeds. After $N$ steps we obtain a
feasible ordering.

Each instance differs from the original one by at most $N$
unary constraints. We make only $O(N^2)$ calls to the decision
algorithm and reuse the space between calls, so the time and
space bounds are unchanged.

This completes the proof of Theorem~\ref{thm:framework}.

\section{Applications to vertex-ordering problems}
\label{sec:applications}

Section~\ref{sec:pathwidth} gives the reduction for
\textsc{Pathwidth}. We apply Theorem~\ref{thm:framework}
to the other three problems.

\subsection{Directed Pathwidth}
\label{sec:directed-pathwidth}

For \textsc{Directed Pathwidth}, a vertex in a prefix
contributes to its width precisely when it has an
in-neighbor outside the prefix. Thus we may forget
a vertex $v$ as soon as $v$ and all its in-neighbors
have been introduced.

Given a directed graph $G=(V,E)$ on $n$ vertices and an
integer $0\leq k<n$, we use the same elements, word $R$,
and local constraints as in Section~\ref{sec:pathwidth}.
Only the comparisons change. For each $v\in V$ we require
\[
    \pi(s_u)<\pi(e_v)
    \qquad\text{for all }u\in N^-(v)\cup\{v\}.
\]

Suppose $G$ has directed pathwidth at most $k$.
Scan $R$ from left to right, introducing the vertices
in an ordering witnessing this bound. At each
$\mathtt{E}$ before the last introduction, $k+1$
vertices are present. At most $k$ of them have an
in-neighbor yet to be introduced, so we may forget
any of the others. After the last introduction we
forget the remaining vertices in any order.

Conversely, in a feasible ordering, at most $k$ vertices
are present just before each introduction. By the
comparisons, these include every previously introduced
vertex with an in-neighbor yet to be introduced.
The order of introductions thus witnesses that $G$
has directed pathwidth at most $k$.

We have $2n$ elements, a binary alphabet, $2n$ local
constraints and a single family of $n+|E|$ comparisons.
Theorem~\ref{thm:framework} and binary search on $k$
give the claimed time and space bounds.

\subsection{Interval Completion}
\label{sec:interval-completion}

For \textsc{Pathwidth} we could prescribe the sequence
of introductions and removals knowing only $n$ and $k$.
For \textsc{Interval Completion} we let the sequence vary.
The sequence alone determines how many edges we add.

Let $G=(V,E)$ be an undirected graph on $n$ vertices
and let $k$ be a nonnegative integer.
We may assume that $k\leq\binom{n}{2}-|E|$, since
adding all missing edges gives an interval graph.
As for \textsc{Pathwidth}, we introduce two elements
$s_v$ and $e_v$ for each vertex $v\in V$, and require
\[
    \pi(s_u)<\pi(e_v)
    \qquad\text{for all }v\in V
    \text{ and }u\in N[v].
\]

Given such an ordering, assign to each vertex $v$ the
interval $[\pi(s_v),\pi(e_v)]$. The resulting interval
graph $H$ contains $G$. Conversely, in any interval
supergraph of $G$, reading the endpoints from left to
right gives such an ordering, provided we break ties
by placing left endpoints before right endpoints.

\subparagraph{Counting the edges.}
Let $C$ count the pairs $(s_u,e_v)$ in which $s_u$
precedes $e_v$. Each vertex contributes one such pair.
Each pair of distinct vertices contributes one if
their intervals are disjoint and two if they intersect.
Thus,
\[
    C=n+\binom{n}{2}+|E(H)|
     =\binom{n+1}{2}+|E(H)|.
\]
Hence $G$ admits an interval completion with at most
$k$ added edges if and only if some ordering satisfies
the above comparisons and
\begin{equation}
    C\leq \binom{n+1}{2}+|E|+k.
    \label{eq:completion-cost}
\end{equation}

To compute $C$ we only need to know which steps are
introductions and which are removals.

\subparagraph{Allowing the sequence to vary.}
We reserve two positions per step, one for an introduction
and one for a removal, starting with the word
\[
    R=(\mathtt{SE})^{2n}.
\]
As before, we require that $s_v$ and $e_v$ receive
the letters $\mathtt{S}$ and $\mathtt{E}$, respectively.
For each $j\in[2n]$, we introduce a dummy element
$d_j$ and require
\[
    \pi(d_j)\in\{2j-1,2j\}.
\]
By bijectivity, the other position of each pair contains
exactly one event. The $j$th step is an introduction if
$d_j$ receives $\mathtt{E}$ and a removal otherwise.

Conversely, place each event at the position of its pair
with the appropriate letter and fill the other position
with $d_j$. This represents any sequence of introductions
and removals and preserves their relative order.

\subparagraph{Checking the number of edges.}
To enforce~\eqref{eq:completion-cost} with $O(n)$ extra
elements, we compute $C$ by a linear-size Boolean circuit.

Place the $2n$ steps from left to right at the leaves of
a complete binary tree, padding on the right with empty
leaves to the next power of two.
For the subsequence below each node, we compute
a triple $(s,e,c)$ counting introductions, removals, and
pairs in which an introduction precedes a removal,
respectively.

The leaves corresponding to introductions, removals,
and empty leaves have values $(1,0,0)$, $(0,1,0)$,
and $(0,0,0)$, respectively.
Given the values $(s_1,e_1,c_1)$ and $(s_2,e_2,c_2)$
of the left and right children, we compute
\[
    (s,e,c)=
    (s_1+s_2,\ e_1+e_2,\ c_1+c_2+s_1e_2).
\]
The product counts the pairs with the introduction in
the left subtree and the removal in the right.
At the root we obtain $c=C$.

At height $h\geq 1$, each number fits in $O(h)$ bits.
Ordinary binary addition and multiplication take
$O(h^2)$ gates of fan-in at most two per node.
With $O(n/2^h)$ nodes at height $h$, the total number
of gates, including the comparison in~\eqref{eq:completion-cost},
is
\[
    O\left(
        n\sum_{h\geq 1}\frac{h^2}{2^h}
    \right)+O(\log n)=O(n).
\]

For each gate $g$, append a copy of $\mathtt{SE}$ to $R$
and restrict two new elements $a_g$ and $b_g$ to these
positions. The output of $g$ is one if $a_g$ receives
$\mathtt{E}$ and zero otherwise.

One local constraint per gate checks its truth table.
Each nonconstant input bit is read from a dummy element
or from the element representing the output of another
gate. With at most two inputs and one output, the
constraint involves at most three elements. We require
the circuit output to be one.

The letters of the dummy elements determine all
circuit inputs. By induction
over the gates, the truth tables then fix the placement
of each pair $a_g,b_g$. Hence an ordering satisfying
the original constraints extends to a feasible ordering
if and only if~\eqref{eq:completion-cost} holds.

The resulting instance has $O(n)$ elements,
an alphabet of size two, $O(n)$ local constraints,
and a single family of $n+2|E|$ comparisons.
We apply Theorem~\ref{thm:framework} and use
binary search to find the smallest feasible $k$.
From the resulting ordering we construct $H$
as above and return $E(H)\setminus E$.

\subsection{Bandwidth}
\label{sec:bandwidth}

Given an undirected graph $G=(V,E)$ on $n$ vertices and
a nonnegative integer $d$, we seek a bijection
$\sigma\colon V\to[n]$ satisfying
\[
    |\sigma(u)-\sigma(v)|\leq d
    \qquad\text{for all }uv\in E.
\]

We may assume that $G$ is connected. Restricting an
ordering to a component cannot increase any edge length,
and we can concatenate the orderings of the components.
The cases $d=0$ and $d\geq n$ are trivial, so assume
$1\leq d<n$.

Following Cygan and Pilipczuk~\cite{CyganP2012},
we write the positions $1,\ldots,n$ from left to
right in $h=\lceil n/(d+1)\rceil$ rows of length
$d+1$, where the last row may be shorter.
For each position $p$, let
\[
    r(p)=\left\lceil\frac{p}{d+1}\right\rceil
    \qquad\text{and}\qquad
    c(p)=1+((p-1)\bmod (d+1))
\]
denote its row and column, respectively.

Reading the columns from left to right, each from
top to bottom, gives the lexicographic order by
$(c(p),r(p))$. Denote the positions in this order
by $p_1,\ldots,p_n$. For $n=7$ and $d=3$, we get
\[
    \begin{array}{cccc}
        1 & 2 & 3 & 4\\
        5 & 6 & 7 &
    \end{array}
    \qquad\longrightarrow\qquad
    1,5,2,6,3,7,4.
\]

\begin{lemma}[Cygan and Pilipczuk~\cite{CyganP2012}]
\label{lem:color-order}
Let $p$ precede $q$ in the above order.
Then
\[
    |p-q|\leq d
    \quad\Longleftrightarrow\quad
    r(p)-r(q)\in\{0,1\}.
\]
\end{lemma}

\begin{proof}
Two positions in the same row differ by at most
$d$, and two positions more than one row apart
differ by more than $d$.
In consecutive rows, the positions differ by at most
$d$ precisely when the lower position lies strictly
to the left of the upper one, i.e., when the lower
position comes first.
\end{proof}

By Lemma~\ref{lem:color-order}, the rows of two positions
and their relative order in the sequence suffice to tell
whether they differ by at most $d$. It is thus natural
to use the row numbers as letters of $R$.
The alphabet has size $\lceil n/(d+1)\rceil$. For large
$d$ this allows us to apply Theorem~\ref{thm:framework}.
For small $d$ we work directly with blocks of consecutive
positions.

\subparagraph{Large bandwidth.}
Suppose $d>n/(\log n)^4$. Take $X=V$ and $R_i=r(p_i)$
for all $i\in[n]$. In our example, $R=\mathtt{1212121}$.

Assigning $v$ to the $i$th position of $R$ places $v$
at position $p_i$ in the vertex ordering. Thus a bijection
$\pi\colon V\to[n]$ gives the ordering $\sigma$ defined
by $\sigma(v)=p_{\pi(v)}$ for all $v\in V$.
For each edge $uv\in E$ we require
\[
    p_{\pi(u)}\leq p_{\pi(v)}+d
    \qquad\text{and}\qquad
    p_{\pi(v)}\leq p_{\pi(u)}+d.
\]

Since $p_1,\ldots,p_n$ is a permutation of $[n]$,
every vertex ordering $\sigma$ corresponds to
a unique bijection $\pi$, and vice versa.
The inequalities above hold exactly when $\sigma$
has bandwidth at most $d$.

Each inequality is a local constraint. Indeed, if
$R_i\leq R_j$, then $p_i\leq p_j+d$. Otherwise,
$p_i>p_j$, and Lemma~\ref{lem:color-order} gives
$p_i\leq p_j+d$ if and only if $i<j$ and $R_i=R_j+1$.

There may be quadratically many such inequalities.
We reduce their number as in Section~\ref{sec:comparisons}.
Let $A$ initially contain both $(u,v)$ and $(v,u)$
for every edge $uv\in E$, where $(u,v)$ represents
$p_{\pi(u)}\leq p_{\pi(v)}+d$.
As before, let $A(x)=\{y\mid (x,y)\in A\}$ and call
$x$ heavy if $|A(x)|>L^2$, where $L=\lceil\log(n+2)\rceil$.

While a heavy vertex remains, we guess the last heavy
vertex $x$ in $\sigma$ and the index $i=\pi(x)$.
For every heavy vertex $z$ and every $y\in A(x)$,
we impose
\[
    p_{\pi(z)}\leq p_i\leq p_{\pi(y)}+d.
\]
We then remove from $A$ all pairs $(z,y)$ with $z$
heavy and $y\in A(x)$. These bounds imply every
inequality we remove. For any feasible ordering,
choosing $x$ and $i$ as above preserves it.

Both bounds are local constraints with one fixed
index $i$. The lower bound has the form considered
above. For the upper bound, the positions in each
row occur from left to right in $p_1,\ldots,p_n$,
so $p_{\pi(z)}\leq p_i$ if and only if
$(R_{\pi(z)},\pi(z))\leq (R_i,i)$ in lexicographic order.

As in Section~\ref{sec:comparisons}, the sets $A(x)$
chosen in different iterations are disjoint, so we
guess at most $n/L^2$ pairs $(x,i)$. Each guess takes
$O(\log n)$ bits. Keeping only the tightest upper
and lower bounds for each vertex leaves
at most $2n+nL^2$ local constraints per branch.
Each instance has $n$ elements and an alphabet of size
$h=\lceil n/(d+1)\rceil=O((\log n)^4)$.
Applying Theorem~\ref{thm:framework} to the
$2^{O(n/\log n)}$ branches one at a time gives the
claimed time and space bounds.

\subparagraph{Small bandwidth.}
Suppose that $d\leq n/(\log n)^4$.
Let $d\leq b\leq n$ be an integer to be chosen later.
We partition the positions $1,\ldots,n$ into
consecutive blocks of length $b$, where the last
block may be shorter.

In each block, we mark the first and last $d$ positions,
or all positions if the block has length at most $2d$.
We guess an injection from the set of all marked
positions into $V$.
Let $S$ be the set of vertices placed so far.

If the guess extends to an ordering of bandwidth at
most $d$, it already determines the block of every
remaining vertex. Indeed, each unoccupied position
is at distance greater than $d$ from all positions
outside its block. A vertex outside $S$ must therefore
lie in the same block as all its neighbors.
It follows that each component of $G-S$ lies in one
block. Since $G$ is connected, each such component
has a neighbor in $S$, whose position identifies
the block.

We discard a guess if the neighbors in $S$ of
some component of $G-S$ lie in different blocks,
if the number of vertices assigned to a block
differs from its length, or if an edge with both
endpoints in $S$ has length greater than $d$.

Every edge between blocks has both endpoints in $S$
and has already been checked. We can thus try all
permutations of the remaining vertices independently
in each block, checking the lengths of its internal edges.

If we succeed in every block, the combined ordering
has bandwidth at most $d$. Conversely, an ordering of
bandwidth at most $d$ gives a guess for which all
blocks succeed.

We guess the occupants of at most $2d\lceil n/b\rceil$
positions and try at most $b!$ permutations per block
for each guess. This takes time
\[
    O^*\left(n^{2d\lceil n/b\rceil}b!\right)
    =n^{O(nd/b+b)}.
\]
Choosing $b=\lceil\sqrt{nd}\rceil$ to balance the two
terms gives a running time of
\[
    n^{O(\sqrt{nd})}
    =2^{O(\sqrt{nd}\log n)}
    =2^{O(n/\log n)}.
\]
Enumerating guesses and permutations one at a time
takes polynomial space.

\medskip

Finally, we compute the bandwidth of $G$ by
binary search on $d$.
This completes the proof of Theorem~\ref{thm:main}.

\section{Conclusion}
\label{sec:conclusion}

We obtained deterministic subexponential-time algorithms
using polynomial space for \textsc{Bandwidth},
\textsc{Pathwidth}, \textsc{Directed Pathwidth}, and
\textsc{Interval Completion}.

Two natural candidates for extending our approach are
\textsc{Cutwidth} and \textsc{Optimal Linear Arrangement}.
For each prefix of an ordering, both count the edges
with exactly one endpoint in the prefix. The former
takes the maximum of these counts and the latter their sum.

In \textsc{Pathwidth} a vertex $v$ contributes one to
the width of a prefix if it belongs to the prefix and
has a neighbor outside it. We may thus forget it once
all vertices in $N[v]$ have been introduced.
In \textsc{Cutwidth}, once we introduce $v$, its
contribution decreases by one with each subsequent
introduction of a neighbor. Introducing an element per
edge would cost quadratically many elements on dense
graphs. Can we reduce both problems to \textsc{Ordering
with Prescribed Letters} using only $O(n)$ elements
under the assumptions of Theorem~\ref{thm:framework}?

Counting valid descriptions does not tell us how many
feasible orderings there are. A feasible ordering may
admit several descriptions, and a single valid description
may represent several feasible orderings.

Given a partial order on $N$ elements, each labeled
with a letter from a binary alphabet, can we count
its linear extensions spelling a prescribed word
in $2^{o(N)}$ time and polynomial space?

\section*{AI methodology}
The results of the paper were obtained with the assistance of the AI tool GPT
Astra 6.3, through a process of interactive prompting and refining.
While studying the recent work of Tandon~\cite{tandon}
on counting linear extensions and that of
OpenAI~\cite{openai} on refuting the Exponential Time
Hypothesis, we noticed that the techniques developed
in these two papers might also be useful for obtaining
subexponential-time algorithms for vertex-ordering
problems. In particular, we identified Tandon's
techniques for reducing the number of comparisons
and using sparse parity tests, together with the
Boolean tensor contraction theorem of OpenAI, as
a promising starting point.

We asked the AI tool to develop deterministic
subexponential-time algorithms using polynomial
space along these lines. In subsequent discussions,
we suggested several modifications to the algorithm
and explored ways of simplifying its construction
and analysis.

The AI tool was also used to help develop and check the proofs, check numerical calculations and improve the English presentation. We take full responsibility for the correctness and
originality of the results and their presentation.

\bibliography{lipics-v2021-sample-article}

\end{document}